\documentclass[letterpaper]{article} 
\usepackage{aaai2027}  
\usepackage[hyphens]{url}  
\usepackage{graphicx} 
\usepackage{natbib}  
\usepackage{caption} 
\usepackage{algorithm}
\usepackage{algorithmic}

\usepackage{booktabs}
\usepackage{multirow}
\usepackage{tabularx}

\usepackage{amsmath}
\usepackage{amssymb}
\usepackage{mathtools}
\usepackage{amsthm}
\usepackage{bm}
\usepackage[table]{xcolor}
\definecolor{oursrow}{gray}{0.92}

\theoremstyle{plain}
\newtheorem{theorem}{Theorem}[section]
\newtheorem{proposition}[theorem]{Proposition}
\newtheorem{lemma}[theorem]{Lemma}
\newtheorem{corollary}[theorem]{Corollary}
\theoremstyle{definition}

\theoremstyle{remark}

\newcommand{\FFT}{\mathcal{F}}
\newcommand{\IFFT}{\mathcal{F}^{-1}}
\newcommand{\Ind}[1]{\mathbf{1}\!\left(#1\right)}
\definecolor{algoblue}{RGB}{0,0,0}

\providecommand{\Return}{\textbf{return }}

\title{Hilbert Watermarking: Balancing Generative Fidelity and Robustness via Structured Frequency Perturbation}
\author{
    Xin Guo\textsuperscript{\rm 1}\equalcontrib,
    Yunqi Xue\textsuperscript{\rm 2}\equalcontrib,
    Huajie Chen\textsuperscript{\rm 1}\equalcontrib\corresponding,
    Yuchen Shi\textsuperscript{\rm 1},
    Jialiang Shen\textsuperscript{\rm 3},\\
    Ruiqi Liu\textsuperscript{\rm 4},
    Chi Liu\textsuperscript{\rm 1},
    Congcong Zhu\textsuperscript{\rm 1},
    Tianqing Zhu\textsuperscript{\rm 1}
}
\affiliations{
    \textsuperscript{\rm 1}City University of Macau\\
    \textsuperscript{\rm 2}Shanghai Jiao Tong University\\
    \textsuperscript{\rm 3}The University of Sydney\\
    \textsuperscript{\rm 4}University of Chinese Academy of Sciences\\
   \{h23090104001, hjchen, d23090120503, chiliu, cczhu, tqzhu\}@cityu.edu.mo, shenjial12345@gmail.com, 12223444lkkk@sjtu.edu.cn, liuruiqi2024@ia.ac.cn
}

\begin{document}
\maketitle

\begin{abstract}

Injecting watermarks into the initial latent noise before the diffusion process has emerged as a promising solution for protecting intellectual property (IP) in AI-generated images. Meanwhile, watermarks can also be viewed as a distributional constraint imposed on the initial latent noise, where stricter constraints on the initial noise can compromise the generative fidelity and complicate the recovery of the watermark's bit messages. Also, they are vulnerable to corruption when the quality of images is degraded during propagation. To address these two problems, we introduce \textbf{Hilbert Watermarking}. First, in the Fourier domain of the initial noise, our method follows a Hilbert curve through a selected mid-to-high frequency region and pairs adjacent Fourier coefficients along the curve. Each bit is encoded in the phase difference of a selected pair using the minimum required rotation, and the coefficient magnitudes are unchanged. This induces a slight perturbation to the initial noise and preserves high visual fidelity. Second, our method encodes each bit multiple times at different positions along the Hilbert curve and searches over rotations to restore their positions during decoding. This enables robust multi-bit recovery after image transformations or quality degradation. We prove that pairing adjacent coefficients along the Hilbert curve allows the encoded bit to be recovered when DDIM inversion changes both phases similarly. This behavior is further demonstrated experimentally among adjacent Fourier coefficients during DDIM inversion. Extensive experiments across diverse stable diffusion models show that Hilbert Watermarking preserves high visual fidelity and outperforms existing methods in watermark verification, multi-bit recovery, and robustness under diverse attacks.

\end{abstract}

\begin{figure}[!t]
\centering
\includegraphics[width=0.98\linewidth]{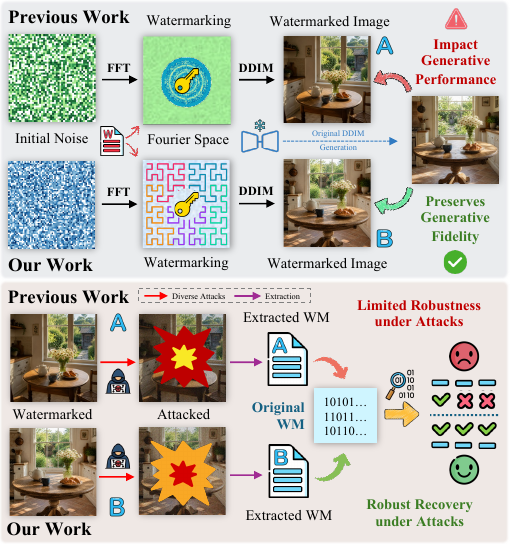}
\caption{\emph{Top:} Previous work embeds ring patterns in the low frequencies, whereas ours modifies only the phase differences of adjacent coefficients along a Hilbert curve in the mid-to-high frequencies. \emph{Bottom:} Repeating each bit across Fourier positions improves message recovery under attacks.}
\label{fig:motivation}
\end{figure}
\section{Introduction}

Recent advances in diffusion models \citep{ho2020ddpm,song2020ddim,rombach2022high,saharia2022photorealistic} have achieved unprecedented fidelity in image synthesis, narrowing the gap between authentic photographs and AI-generated content. While this capability benefits creative applications, it also raises concerns over misinformation and intellectual property infringement. Watermarking therefore provides an important means of content attribution~\citep{chen2024deep}. Image watermarking methods for diffusion models can be categorized as post-processing or in-processing~\citep{an2024waves}. Post-processing methods add a watermark to the generated image using manually designed transforms or learned image encoders, whereas in-processing methods embed it during generation \citep{shih2017digital,zhang2019robust,sander2024watermark}. For instance, industrial systems such as SynthID-Image \citep{gowal2025synthid} already integrate imperceptible watermarks into generative pipelines at scale.

In-processing methods embed a key-dependent pattern or bit sequence during generation by modifying the model or the sampled initial noise \citep{an2024waves}.  Detection compares the watermark recovered from a candidate image with the expected watermark. Stable Signature embeds a binary signature through VAE decoding, while WOUAF incorporates user fingerprints into decoder weights through weight modulation \citep{fernandez2023stable,kim2024wouaf}. Among initial-noise methods, Tree-Ring imprints a ring pattern near the low-frequency center of the noise Fourier transform, and RingID places heterogeneous watermarks in different channels of the initial latent noise~\citep{wen2023tree,ci2024ringid}.  RingID shows that Tree-Ring introduces an unintended shift in the Gaussian noise distribution; this departure can reduce image quality and variability \citep{ci2024ringid,gunn2024undetectable}. To preserve the Gaussian prior, Gaussian Shading uses watermark randomization and distribution-preserving sampling, whereas PRC uses a pseudorandom error-correcting code to sample the initial noise \citep{yang2024gaussian,gunn2024undetectable}. However, rotation and crop/scale reduce their bit accuracy~\citep{li2025gaussmarker}. GaussMarker improves robustness to these transformations using a learnable Gaussian Noise Restorer that requires training~\citep{li2025gaussmarker}. Thus, recovering multi-bit watermarks after image transformations without sacrificing fidelity or requiring additional training remains challenging.

To address these limitations, we propose Hilbert Watermarking. A Hilbert curve orders selected mid-to-high frequency positions and pairs coefficients that are adjacent on the Fourier grid. Each bit is encoded in a pair's phase difference by the smallest required rotation, and both magnitudes remain unchanged. Unlike ring patterns that shift the noise distribution, this edit confines the deviation from the Gaussian prior to the sparse keyed phase differences. Generation and inversion shift the phases of adjacent coefficients by similar amounts: the common shift cancels in the pairwise phase difference and preserves the encoded bit. Each bit is repeated at one site in every section of the Hilbert traversal, and the detector aggregates the resulting scores by their median, so the bit remains correct unless more than half of its scores indicate the wrong value. Geometric transformations also misalign the Fourier positions used for embedding; the detector searches candidate inverse rotations to restore the alignment before decoding. Overall, Hilbert Watermarking provides robust multi-bit recovery under diverse attacks while preserving generative fidelity, without additional model training.

Our primary contributions are summarized as follows:
\begin{itemize}
\item \textbf{Hilbert-Guided Phase Embedding.}
We encode bits in the phase differences of sparse adjacent Fourier pairs selected along a Hilbert curve. The embedding preserves the coefficient magnitudes and hence the energy of the initial noise, maintaining generative fidelity.

\item \textbf{Robust Multi-Bit Recovery.}
We repeat each bit across different sections of the Hilbert curve and combine rotation synchronization with median decoding, enabling reliable recovery under image distortions and geometric transformations.

\item \textbf{Noise Perturbation and Recovery Analysis.}
We analyze the phase changes introduced by embedding and derive conditions for correct recovery after DDIM inversion. Experiments on SD~1.5, SD~2.1, and SDXL show that Hilbert Watermarking preserves generative fidelity and outperforms existing methods in verification and multi-bit recovery under diverse attacks.

\end{itemize}

\section{Related Work and Preliminaries}

\subsection{Diffusion Sampling and Inversion}

A latent diffusion model with parameters $\theta$ maps terminal-step noise $\mathbf{z}_T\sim\mathcal{N}(\mathbf{0},\mathbf{I})$ and text condition $\mathbf{c}$ to an image $\mathbf{x}$:
\begin{equation}
\mathbf{x}=G_\theta(\mathbf{z}_T,\mathbf{c}),
\label{eq:sampling_map}
\end{equation}
where $G_\theta$ is the frozen DDIM sampler. For a candidate image $\mathbf{x}'$, its initial-noise estimate is
\begin{equation}
\widehat{\mathbf{z}}_T
=\mathcal{I}_\theta(\mathbf{x}',\mathbf{c}_\varnothing).
\label{eq:recovered_inversion}
\end{equation}
Here, $\mathcal{I}_\theta$ is DDIM inversion and $\mathbf{c}_\varnothing$ is null-prompt conditioning.

\subsection{Watermarking in Diffusion Models}

\paragraph{Post-processing watermarks.}
Post-processing methods modify images after synthesis. Traditional methods use spatial- or frequency-domain transforms; learned systems include HiDDeN, RivaGAN, StegaStamp, and MBRS
\citep{shih2017digital,zhu2018hidden,zhang2019robust,tancik2020stegastamp,jia2021mbrs}. Watermark Anything embeds messages in selected regions \citep{sander2024watermark}. This separate step can be disabled in open-source pipelines \citep{kim2024wouaf,ci2025wmadapter}.

\paragraph{In-processing watermarks.}
In-processing methods that modify the model or the initial noise share the form
\begin{equation}
\mathbf{x}=G_{\theta'}\bigl(\mathsf{E}(\mathbf{z}_T,\mathbf{m};k),\mathbf{c}\bigr),
\label{eq:wm_unified}
\end{equation}
where $\theta'$ are the generation parameters and $\mathsf{E}$ embeds a bit message $\mathbf{m}$ into the sampled noise $\mathbf{z}_T$ under a secret key $k$.

Tuning-based methods use watermarked parameters \mbox{$\theta'\neq\theta$} and leave the noise unchanged, $\mathsf{E}(\mathbf{z}_T,\mathbf{m};k)=\mathbf{z}_T$. Stable Signature embeds a binary signature during VAE decoding. LaWa adds coarse-to-fine embedding modules, WOUAF modulates decoder weights with user fingerprints, and WMAdapter adds a contextual adapter to the VAE decoder \citep{fernandez2023stable,rezaei2024lawa,kim2024wouaf,ci2025wmadapter}.

Tuning-free methods keep $\theta'=\theta$. Initial-noise methods generate from the watermarked noise $\widetilde{\mathbf{z}}_T=\mathsf{E}(\mathbf{z}_T,\mathbf{m};k)$, whereas ROBIN embeds a watermark in an intermediate diffusion state \citep{huang2024robin}. Tree-Ring embeds ring patterns in the Fourier space of the initial noise, while RingID places heterogeneous watermarks in different initial-noise channels for multi-key identification \citep{wen2023tree,ci2024ringid}. Gaussian Shading uses watermark diffusion, randomization, and distribution-preserving sampling. PRC selects initial noise using a pseudorandom error-correcting code, while Spherical Watermark uses binary embedding and spherical mapping \citep{yang2024gaussian,yang2025gaussian,gunn2024undetectable,hu2026spherical}. GaussMarker embeds watermarks in spatial and frequency domains and uses a Gaussian Noise Restorer \citep{li2025gaussmarker}. The concurrent LAW rotates pairs of latent entries \citep{zheng2026law}. Hilbert Watermarking instead encodes relative phases of sparse adjacent Fourier pairs without changing their magnitudes.

\subsection{Hilbert Space-Filling Curves}
\label{sec:hilbert_curve}

A Hilbert curve~\citep{hilbert1891stetige,sagan2012space} $h$ with order $L$, denoted by $h_L$, visits every cell of a $2^L\times2^L$ grid exactly once, with consecutive cells adjacent on the grid:
\begin{equation}
h_L:\{0,\ldots,4^L-1\}\to\{0,\ldots,2^L-1\}^2.
\label{eq:hilbert_map}
\end{equation}
Here, $h_L(t)$ is the grid coordinate at rank $t$. The order-$1$ curve follows the U-shaped sequence $\bigl((0,0),(0,1),(1,1),(1,0)\bigr)$.

Higher-order curves are formed from four transformed copies of the preceding order. Let $h_L(t)=(u,v)$ and $n_L=2^L$. The recursive definition is
\begin{equation}
h_{L+1}(p4^L+t)=
\begin{cases}
(v,u), & p=0,\\
(u,v+n_L), & p=1,\\
(u+n_L,v+n_L), & p=2,\\
(2n_L-1-v,n_L-1-u), & p=3.
\end{cases}
\label{eq:hilbert_recursion}
\end{equation}
Here, $p$ identifies one of the four copies and $t$ is the rank within that copy. This construction ensures $\|h_L(t+1)-h_L(t)\|_1=1$, where $\|\cdot\|_1$ is the Manhattan distance, while each recursive block occupies a square region of the grid.

For an FFT grid coordinate $\omega=(\omega_1,\omega_2)$, define its Hilbert rank as $\pi_L(\omega)=h_L^{-1}((\omega_1,\omega_2))$. Sorting the frequencies by this rank follows the Hilbert curve. Section~\ref{sec:support} forms coefficient pairs from consecutive frequencies that are adjacent on the FFT grid and divides the resulting pairs into contiguous strata.

\section{Method}
\label{sec:method}

\subsection{Threat Model}
\label{sec:threat_model}

\paragraph{Model owner.}
A model owner deploys a frozen diffusion model as an image generation service. Each output contains a watermark message embedded with a secret key. To verify a candidate image $\mathbf{x}'$, the owner uses a fixed DDIM inversion procedure to estimate its initial noise. The watermark is then decoded with the same key. The original prompt and generation seed are not required.

\paragraph{Adversary.}
An adversary obtains a watermarked image and modifies it into a candidate $\mathbf{x}'$ that evades verification while preserving its semantic content. The adversary knows the embedding and verification algorithms but has no access to the secret key, the embedded message, or verifier outputs. Attacks include common image processing, geometric transformations, diffusion-based regeneration, autoencoder re-encoding, and image editing.

\subsection{Overview}
\label{sec:overview}

Hilbert Watermarking embeds a $B$-bit message in the Fourier coefficients of the initial noise. A Hilbert curve orders selected positions in a mid-to-high frequency region. Consecutive positions that are adjacent on the Fourier grid form coefficient pairs, which are divided into $R$ sections. A secret key assigns every bit to one pair and one latent channel in each section. The bit is encoded in the phase difference of the pair using the smallest required rotation, without changing either coefficient magnitude.

Given a candidate image, null-prompt DDIM inversion estimates its initial noise. The detector tests inverse rotations and selects the one that best realigns the Fourier positions used for embedding. It then decodes each bit from the median of its $R$ scores. Verification counts the matches between the recovered and expected messages and compares the count with the threshold for the target false-positive rate.

\begin{figure*}[tb]
    \centering
    \includegraphics[width=1\linewidth]{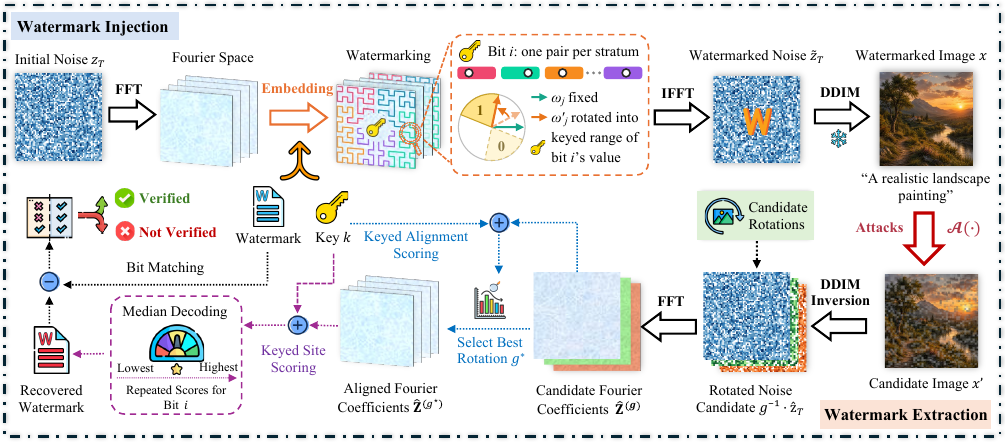}
        \caption{Overview of Hilbert Watermarking. \emph{Injection:} Each message bit is encoded in the phase differences of adjacent Fourier pairs selected along a Hilbert curve, and the modified initial noise is used for DDIM generation. \emph{Extraction:} DDIM inversion estimates the initial noise from a candidate image. The detector corrects rotation, takes the median of the repeated scores for each bit, and compares the recovered message with the expected watermark.}
    \label{fig:overview}
\end{figure*}

\subsection{Hilbert Phase Site Construction}
\label{sec:support}

Let $\mathbf{Z}=\FFT(\mathbf{z}_T)$, where $\mathbf{Z}_c(\omega)$ denotes the Fourier coefficient at frequency $\omega$ in channel $c$. Because $\mathbf{z}_T$ is real-valued, $\mathbf{Z}$ has Hermitian symmetry. We retain one representative from each non-self-conjugate Hermitian pair and keep the frequencies in a selected mid-to-high frequency region $\mathcal{B}_2$. This region excludes the lowest frequencies, which strongly affect coarse image structure. Sorting the retained frequencies by Hilbert rank produces
$\Omega=(\Omega_0,\ldots,\Omega_{|\Omega|-1})$.

\paragraph{Frequency pair construction.}
We group consecutive entries of $\Omega$ into non-overlapping pairs and retain
only those adjacent on the FFT grid. The retained pairs are indexed in Hilbert
order as $P_n=(\omega_n,\omega_n')$, where
$n=0,\ldots,N_{\mathrm{pair}}-1$ and
$\|\omega_n'-\omega_n\|_1=1$. We call $\omega_n$ and $\omega_n'$ the anchor and partner frequencies, respectively. Similar inversion-induced phase errors at adjacent frequencies largely cancel in their difference, supporting robust recovery.

\paragraph{Repetition across Hilbert strata.}
Let $B$, $C$, and $R$ denote the message length, number of latent channels, and repetition factor. Assuming $C\mid B$, we set $K=B/C$. We divide the ordered frequency pairs into $R$ contiguous strata of nearly equal size, where each stratum is one section of the Hilbert traversal. The pair indices in stratum
$r$ are
\begin{equation}
I_r=\bigl[\lfloor rN_{\mathrm{pair}}/R\rfloor,
\lfloor(r+1)N_{\mathrm{pair}}/R\rfloor\bigr).
\label{eq:hilbert_strata}
\end{equation}

The key selects $K$ frequency pairs from each stratum. Each pair is used in all $C$ latent channels, giving $KC=B$ phase sites per stratum, one for each message bit; a phase site is one frequency pair in one channel.

Site $j$ uses frequency pair $(\omega_j,\omega_j')$ in channel $c_j$ and carries bit $b_j$. For bit $i$, let $\mathcal{J}_i=\{j:b_j=i\}$ denote its assigned sites. Each bit has $|\mathcal{J}_i|=R$, with one site in every stratum and its channel index advancing by one per repetition.

\subsection{Keyed Relative-Phase Embedding}
\label{sec:keyed_embedding}
At site $j$, message bit $m_{b_j}$ is encoded in the phase difference between the paired coefficients at $\omega_j$ and $\omega_j'$ in channel $c_j$. Let $s_i=2m_i-1$ denote the sign of bit $i$. For the Fourier coefficients
$\mathbf{A}\in\mathbb{C}^{C\times H\times W}$ of a latent with $C$ channels, height $H$, and width $W$, define the relative phase at site $j$ as $\Delta_j(\mathbf{A}) =\arg\mathbf{A}_{c_j}(\omega_j') -\arg\mathbf{A}_{c_j}(\omega_j)$. The secret key generates an offset $\phi_j\in[0,2\pi)$ for each site. These offsets are modeled as independent uniform variables and are generated independently of the pair selection. The score at site $j$ is
\begin{equation}
q_j(\mathbf{A})=\cos\!\bigl(\Delta_j(\mathbf{A})-\phi_j\bigr).
\label{eq:projection}
\end{equation}

Let $\widetilde{\mathbf{Z}}$ denote the Fourier coefficients after embedding. We rotate the phase of the partner coefficient $\omega_j'$ by the smallest angle that satisfies
\begin{equation}
s_{b_j}\,q_j(\widetilde{\mathbf{Z}})\ge\mu,
\label{eq:quadrant}
\end{equation}
where $\mu\in(0,1)$ is the phase margin. The anchor coefficient at $\omega_j$ remains unchanged, and the magnitudes of both coefficients are preserved. We also update the conjugate of the partner coefficient to maintain Hermitian symmetry. Because phase rotation does not change the distribution of a circularly symmetric coefficient, the embedding preserves the Gaussian prior exactly after averaging over the uniform key offsets (proof in Appendix Sec.~B.1).

Finally, the inverse FFT gives the watermarked initial noise $\widetilde{\mathbf{z}}_T=\IFFT(\widetilde{\mathbf{Z}})$.

\subsection{Watermark Recovery and Verification}
\label{sec:decoding}
\label{sec:recovery}

\begin{table*}[t]
\centering

\footnotesize
\setlength{\tabcolsep}{2pt}
\renewcommand{\arraystretch}{1.05}
\begin{tabularx}{\textwidth}{@{}l*{6}{>{\centering\arraybackslash}X}@{}}
\toprule
\multicolumn{1}{c}{\multirow{2}{*}{Method}} & \multicolumn{6}{c}{Metrics} \\
\cmidrule(l){2-7}
& TPR (Clean) $\uparrow$ & TPR (Overall) $\uparrow$ & BA (Clean)  $\uparrow$& BA (Overall) $\uparrow$ & FID $\downarrow$ & CLIP cosine $\uparrow$ \\
\midrule
Stable Diffusion & \textsc{N/A} & \textsc{N/A} & \textsc{N/A} & \textsc{N/A} & $25.31\pm0.19$ & $0.3679 \pm 0.0008$ \\
\midrule
DwtDct & 0.835/0.868 & 0.246/0.250 & 0.8040/0.8025 & 0.5729/0.5678 & $24.99\pm 0.21$ & $0.3665 \pm 0.0007$ \\
DwtDctSvd & \textbf{1.000/1.000} & 0.562/0.590 & 0.9998/0.9985 & 0.7071/0.7231 & $24.53\pm0.22$ & $0.3652 \pm 0.0011$ \\
RivaGAN & 0.930/0.953 & 0.724/0.761 & 0.9799/0.9921 & 0.8544/0.8603 & $\bm{24.52\pm 0.16}$ & $0.3660\pm 0.0008$ \\
Stable Signature & \textbf{1.000/1.000} & 0.566/0.535 & 0.9988/0.9976 & 0.7641/0.7627 & $25.49\pm0.19$ & $0.3711\pm0.0026$ \\
Tree-Ring & \textbf{1.000/1.000} & 0.807/0.843 & \textsc{N/A} & \textsc{N/A} & $25.56\pm0.15$ & $0.3672\pm0.0006$\\
RingID & 0.970/\textbf{1.000} & 0.915/0.914 & \textsc{N/A} & \textsc{N/A} & $25.55\pm0.15$ & $0.3669\pm0.0005$ \\
Gaussian Shading & \textbf{1.000/1.000} & 0.849/0.867 & 0.9989/0.9992 & 0.9264/0.9243 & $25.01 \pm 0.16 $ & $\bm{0.3731\pm0.0005}$ \\
PRC & 0.999/\textbf{1.000} & 0.867/0.873 & 0.9999/\textbf{1.0000} & 0.9213/0.9297 &$24.91\pm 0.19$& $0.3622 \pm0.0011 $ \\
Spherical Watermark & 0.999/0.999 & 0.983/0.990 & 0.9999/0.9999 & 0.9053/0.9150 & $25.28\pm0.24$ & $0.3679\pm0.0007$ \\
GaussMarker & 0.999/\textbf{1.000} & 0.983/0.989 & \textbf{1.0000}/0.9999 & 0.9798/0.9778 & $25.22\pm0.17$ & $0.3683\pm0.0004$\\
\addlinespace[0.15em]
\rowcolor{oursrow}
\textbf{Ours} & \textbf{1.000/1.000} & \textbf{0.989/0.993}
& 0.9999/\textbf{1.0000} & \textbf{0.9889/0.9908}
& $25.29 \pm 0.22$ & $\bm{0.3731\pm0.0007}$\\
\bottomrule
\end{tabularx}
\caption{Comparison with existing watermarking methods on COCO. TPR is measured at $1\%$ FPR; paired TPR and BA entries report SD~1.5/2.1. \emph{Overall} averages the nine fixed post-processing attacks and the $75^\circ$ rotation; clean images are reported separately. FID and CLIP image--text cosine similarity are evaluated on SD~2.1 and reported as the mean $\pm$ sample standard deviation over ten batches. Each method uses its configured message length. Bold marks the best value per metric and backbone, including ties.}
\label{tab:main}
\end{table*}

\begin{figure*}[tb]
\centering
\includegraphics[width=\textwidth]{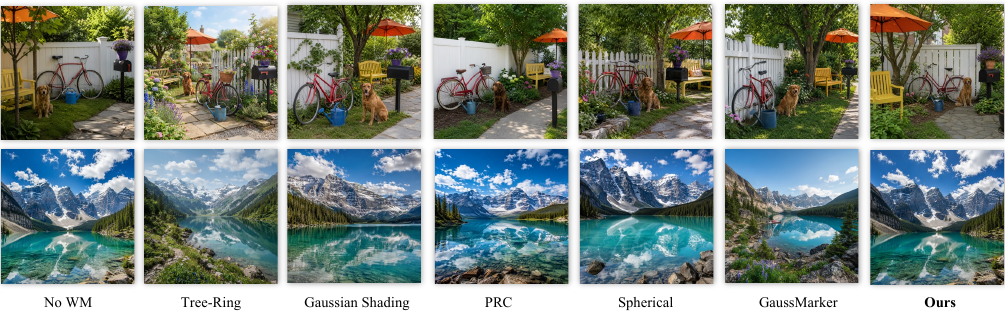}
\caption{Examples of images generated with different watermarking methods under DDIM sampling. Rows show DrawBench (top) and COCO (bottom) prompts. Each row uses a common prompt and base random seed.}
\label{fig:qualitative}
\end{figure*}

\begin{table*}[tb]
\centering
\footnotesize
\setlength{\tabcolsep}{1pt}
\renewcommand{\arraystretch}{1.05}
\begin{tabular*}{\textwidth}{@{\extracolsep{\fill}}l*{8}{c}>{\columncolor{oursrow}}c@{}}
\toprule
\multicolumn{1}{c}{\multirow{2}{*}{Attack}} & \multicolumn{9}{c}{Methods} \\
\cmidrule(l){2-10}
& DwtDct & DwtDctSvd & RivaGAN & Stable Sig. & Gaussian Shad. & PRC & Spherical & GaussMarker & \textbf{Ours} \\
\midrule
Clean & 0.804/0.803 & \textbf{1.000}/0.999 & 0.980/0.992
& 0.999/0.998 & 0.999/0.999 & \textbf{1.000/1.000}
& \textbf{1.000/1.000} & \textbf{1.000/1.000} & \textbf{1.000/1.000} \\
JPEG & 0.620/0.615 & 0.619/0.608 & 0.795/0.818
& 0.805/0.802 & 0.989/0.986 & 0.965/0.978
& 0.955/0.965 & 0.987/0.991 & \textbf{0.994/0.995} \\
Random crop & 0.520/0.515 & 0.580/0.600 & 0.950/0.960
& 0.790/0.780 & 0.972/0.972 & 0.972/0.980
& 0.865/0.897 & \textbf{0.990}/0.985 & 0.989/\textbf{0.991} \\
Random drop & 0.540/0.535 & \textbf{0.991/0.991} & 0.930/0.945
& 0.700/0.690 & 0.972/0.964 & 0.980/0.985
& 0.934/0.940 & 0.963/0.963 & 0.982/0.984 \\
Gaussian blur & 0.600/0.590 & 0.660/0.700 & 0.832/0.837
& 0.650/0.660 & \textbf{0.999/0.999} & 0.990/0.995
& 0.992/0.994 & 0.997/0.995 & 0.994/0.995 \\
Median filter & 0.570/0.565 & 0.975/0.978 & 0.962/0.970
& 0.749/0.752 & \textbf{0.998/0.999} & 0.988/0.992
& 0.990/0.992 & 0.991/0.996 & 0.992/0.993 \\
Gaussian noise & 0.530/0.525 & 0.745/0.759 & 0.840/0.878
& 0.900/0.880 & 0.944/0.941 & 0.950/0.970
& 0.818/0.822 & 0.954/0.959 & \textbf{0.986/0.988} \\
S\&P noise & 0.510/0.508 & 0.418/0.422 & 0.888/0.863
& 0.829/0.812 & 0.923/0.923 & 0.940/0.962
& 0.910/0.921 & \textbf{0.988/0.991} & \textbf{0.988}/0.990 \\
Resize & 0.540/0.535 & 0.425/0.502 & 0.960/0.973
& 0.500/0.540 & 0.975/0.949 & 0.965/0.976
& 0.968/0.972 & 0.955/0.921 & \textbf{0.991/0.992} \\
Brightness & 0.779/0.772 & 0.743/0.756 & 0.867/0.837
& 0.837/0.852 & 0.976/\textbf{0.998} & 0.960/0.958
& 0.971/0.975 & 0.990/0.989 & \textbf{0.991}/0.991 \\
Rotation & 0.520/0.518 & 0.915/0.915 & 0.520/0.522
& 0.881/0.859 & 0.516/0.512 & 0.503/0.501
& 0.650/0.672 & \textbf{0.983}/0.988 & 0.982/\textbf{0.989} \\
\midrule
\textit{Overall Avg.}& 0.573/0.568 & 0.707/0.723
& 0.854/0.860 & 0.764/0.763 & 0.926/0.924 & 0.921/0.930
& 0.905/0.915 & 0.980/0.978 & \textbf{0.989/0.991}  \\
\bottomrule
\end{tabular*}
\caption{Bit accuracy (BA) under post-processing and geometric distortions on COCO. Paired entries report SD~1.5/SD~2.1. \emph{Overall Avg.} averages the ten attacks, excluding clean images. Bold marks the best value per attack and backbone, including ties.}
\label{tab:robust_main}
\end{table*}

For a candidate $\mathbf{x}'$, the detector computes $\widehat{\mathbf{z}}_T$ by \eqref{eq:recovered_inversion}.

\paragraph{Rotation synchronization.}
A spatial rotation moves the recovered Fourier coefficients away from the frequency pairs used for embedding. The detector therefore searches over a finite set $\mathcal{G}$ of in-plane rotations; the default $\mathcal{G}_{\mathrm{rot}}$ covers $-90^\circ$ to $90^\circ$ in $1^\circ$ steps. For each $g\in\mathcal{G}$, it applies the Fourier transform to the inverse-rotated latent: $\widehat{\mathbf{Z}}^{(g)} =\FFT(g^{-1}\!\cdot\widehat{\mathbf{z}}_T)$ and represents the relative phase by $y_j(\mathbf{A})=\exp\!\bigl(\mathrm{i}\Delta_j(\mathbf{A})\bigr)$.

The two bit centers differ by $\pi$, so squaring $y_j$ removes the bit value. At the correct alignment, the terms
$e^{-\mathrm{i}2\phi_j}y_j(\widehat{\mathbf{Z}}^{(g)})^2$ have similar phases and reinforce one another; if the recovered phases are independent of the key offsets, their expectation is zero. We define
\begin{equation}
\mathcal{S}(g) =\sum_{c=1}^{C}\left|\sum_{j:c_j=c}e^{-\mathrm{i}2\phi_j} y_j\bigl(\widehat{\mathbf{Z}}^{(g)}\bigr)^2 \right|.
\label{eq:sync_score}
\end{equation}
The selected rotation is
\begin{equation}
g^\star
=
\arg\max_{g\in\mathcal{G}}\mathcal{S}(g).
\label{eq:sync}
\end{equation}
This synchronization depends on the secret key but not on the embedded message. After alignment, we set $\widehat{\mathbf{Z}}=\widehat{\mathbf{Z}}^{(g^\star)}$ and evaluate the site scores $v_j=q_j(\widehat{\mathbf{Z}})$.

\paragraph{Median decoding.}
Bit $i$ is carried by the $R$ sites in $\mathcal{J}_i$, one from each stratum. Its aggregate score is
\begin{equation}
\Lambda_i
=
\operatorname{median}_{j\in\mathcal{J}_i}v_j.
\label{eq:median_decode}
\end{equation}
The decoded bit is $1$ when $\Lambda_i>0$ and $0$ when $\Lambda_i<0$. The median retains the correct sign whenever a majority of the $R$ scores does.

\paragraph{Verification and traceability.}
The recovered vector $\widehat{\mathbf{m}}\in\{0,1\}^B$ serves as a multi-bit identifier for traceability. To verify a known signature $\mathbf{m}^\star$, we compute
\begin{equation}
\mathrm{BA}(\mathbf{x}')
=
\frac{1}{B}
\sum_{i=1}^{B}
\Ind{\widehat m_i=m_i^\star}.
\label{eq:bit_accuracy}
\end{equation}
For a target false-positive rate $\alpha$, the candidate is accepted when $\mathrm{BA}(\mathbf{x}')\ge\tau_\alpha$. The exact binomial null gives $\tau_\alpha$ in closed form, with no held-out calibration set (proof in Appendix Sec.~B.5).

\section{Experiments}

\subsection{Experimental Setup}
\paragraph{Implementation details.}
We evaluate SD~1.5, SD~2.1, and SDXL~\citep{rombach2022high,podell2024sdxl}. The main tables use SD~1.5/2.1, both with $4\times64\times64$ latents; SDXL uses the same parameters on its $4\times128\times128$ latent. Generation uses 50 deterministic DDIM steps with guidance $7.5$, and null-prompt inversion uses 50 steps with guidance $1.0$. Unless stated otherwise, $B=256$, $C=4$, $R=5$, $\mu=0.3$, and $\mathcal{B}_2=[3/16,9/16]$. All experiments use PyTorch on eight NVIDIA A100 GPUs (80\,GB).

\paragraph{Watermark baselines.}
We compare image-space watermarks (DwtDct, DwtDctSvd, and RivaGAN), the model-tuned Stable Signature~\citep{fernandez2023stable}, and tuning-free latent watermarks: Tree-Ring~\citep{wen2023tree}, RingID~\citep{ci2024ringid}, Gaussian Shading~\citep{yang2024gaussian}, PRC~\citep{gunn2024undetectable}, Spherical Watermark~\citep{hu2026spherical}, and GaussMarker~\citep{li2025gaussmarker}. For advanced attacks, we add TrustMark~\citep{bui2025trustmark} and Robust-Wide~\citep{hu2024robustwide}. In Tables~\ref{tab:main} and~\ref{tab:robust_main}, configurable baselines use 256-bit messages, whereas fixed-length extractors retain their native lengths; Tree-Ring and RingID report detection or identification rather than BA.

\paragraph{Metrics and attacks.}
We evaluate on COCO~2017~\citep{lin2014coco} with matched prompts, base seeds, and attack randomness across methods. We measure image fidelity with FID~\citep{heusel2017gans} and prompt alignment with the mean cosine similarity of paired CLIP image and text embeddings~\citep{radford2021learning}. BA measures message recovery and TPR@$1\%$FPR measures verification. The binomial null sets our threshold at $148$ of $256$ matching bits; baseline thresholds are set on held-out negative images. We test common post-processing and geometric distortions, regeneration, re-encoding, and instruction-driven editing. Appendix Sec.~C lists the baseline configurations, image counts, metric computations, and attack strengths.

\subsection{Main Results}

\paragraph{Fidelity.}
On SD~2.1, Hilbert Watermarking achieves an FID of $25.29$, compared with $25.31$ for the unwatermarked model, and a mean CLIP cosine similarity of $0.3731$, tied for the highest in Table~\ref{tab:main}. Figure~\ref{fig:qualitative} shows DrawBench and COCO examples generated from matched prompts and base seeds. These results are consistent with the key-averaged prior invariance of the embedding.

\paragraph{Robustness.}
Across ten fixed attacks, our method achieves the highest average TPR and BA on SD~1.5/2.1 (Table~\ref{tab:main}). BA remains at least $0.982$ for every attack in Table~\ref{tab:robust_main}, including a $75^\circ$ rotation. Using the same parameters, it reaches attack-average BA/TPR of $0.989/0.993$ on SDXL (Appendix Sec.~D.1). Under the advanced attacks in Table~\ref{tab:advanced_main}, it also achieves the highest average BA for both regeneration and editing; Appendix Sec.~D.2 reports individual attacks.

\paragraph{Verification and recovery.}
On clean SD~1.5/2.1 images, TPR is $1.000$ and BA is at least $0.9999$ (Table~\ref{tab:main}). Matching-bit counts for $10{,}000$ watermark-free images and wrong-key tests follow the predicted binomial null (Appendix Sec.~C.4).

\begin{figure}[tb]
\centering
\includegraphics[width=\columnwidth]{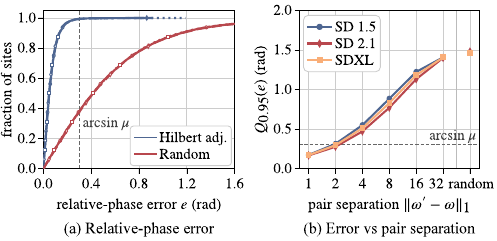}
\caption{Relative-phase error after clean DDIM inversion. (a) Empirical CDF for Hilbert-adjacent and random nonadjacent pairs (solid/circles, dashed/diamonds, and dotted/squares denote SD~1.5, SD~2.1, and SDXL); the height at $\arcsin\mu$ is the fraction of sites satisfying the recovery condition. (b) The $95$th percentile versus the grid separation of the paired frequencies.}
\label{fig:phase_recovery}
\end{figure}

\paragraph{Mechanism validation.}
A site is recovered correctly when the phase changes at its two frequencies differ by less than $\arcsin\mu$ (proof in Appendix Sec.~B.4). After clean inversion, at least $95\%$ of Hilbert-adjacent sites satisfy this condition on all three backbones (Figure~\ref{fig:phase_recovery}). Random nonadjacent pairs violate it more often, and the $95$th-percentile relative-phase error increases with grid separation.

\subsection{Ablation Experiments}

\paragraph{Ablation on modules.}
Table~\ref{tab:core_ablation} isolates Hilbert ordering, stratified repetition with median decoding, and rotation search on COCO with SD~1.5/2.1 under the same relative-phase encoder, message length, and site count; disabled components use row-major traversal, unstratified mean decoding, or no rotation correction, respectively. Hilbert ordering and stratified median decoding together reach a higher BA than either alone, and adding rotation search gives the highest BA and TPR. Appendix Sec.~D.3 reports per-attack results and compares Z-order, row-major, and random serialization.

\begin{table}[tb]
\centering
\footnotesize
\setlength{\tabcolsep}{4.0pt}
\begin{tabularx}{\linewidth}{@{}l*{3}{>{\centering\arraybackslash}X}@{}}
\toprule
\multirow{2}{*}{Method} & \multirow{2}{*}{$B$}
& \multicolumn{2}{c}{BA $\uparrow$} \\
\cmidrule(l){3-4}
& & Re-gen. & Editing \\
\midrule
DwtDct           & 32  & 0.497 & 0.506 \\
DwtDctSvd        & 32  & 0.487 & 0.489 \\
RivaGAN          & 32  & 0.537 & 0.699 \\
TrustMark        & 100 & 0.740 & 0.823 \\
Robust-Wide      & 64  & 0.948 & 0.924 \\
PRC              & 100 & 0.893 & 0.893 \\
Spherical        & 100 & 0.949 & 0.931 \\
GaussMarker      & 100 & 0.951 & 0.936 \\
\rowcolor{oursrow}
\textbf{Ours}    & \textbf{100} & \textbf{0.968} & \textbf{0.955} \\
\bottomrule
\end{tabularx}
\caption{Average bit accuracy under advanced attacks on COCO with SD~2.1. For a fair comparison, we set our message length to $B=100$. Re-gen. and Editing average three and four attacks, respectively.}
\label{tab:advanced_main}
\end{table}

\begin{table}[tb]
\centering
\footnotesize
\setlength{\tabcolsep}{5.2pt}
\begin{tabular}{ccccc}
\toprule
\multicolumn{3}{c}{Modules} & \multicolumn{2}{c}{Metrics $\uparrow$} \\
\cmidrule(lr){1-3}\cmidrule(lr){4-5}
Hilbert & Robust Rec. & Sync. & TPR@$1\%$FPR & Bit Acc. \\
\midrule
$\checkmark$ &              &              & 0.813/0.822 & 0.860/0.828 \\
             & $\checkmark$ &              & 0.810/0.819 & 0.851/0.855 \\
$\checkmark$ & $\checkmark$ &              & 0.891/0.895 & 0.941/0.942 \\
$\checkmark$ &              & $\checkmark$ & 0.911/0.917 & 0.905/0.874 \\
\rowcolor{oursrow}
$\checkmark$ & $\checkmark$ & $\checkmark$
& \textbf{0.989/0.993} & \textbf{0.989/0.991} \\
\bottomrule
\end{tabular}
\caption{Core module ablation on COCO; paired entries report SD~1.5/SD~2.1. Overall TPR@$1\%$FPR and BA average the nine fixed post-processing attacks and the $75^\circ$ rotation; clean images are excluded. Robust Rec. denotes order-stratified repetition with median aggregation.}
\label{tab:core_ablation}
\end{table}

\begin{figure}[tb]
\centering
\includegraphics[width=\columnwidth]{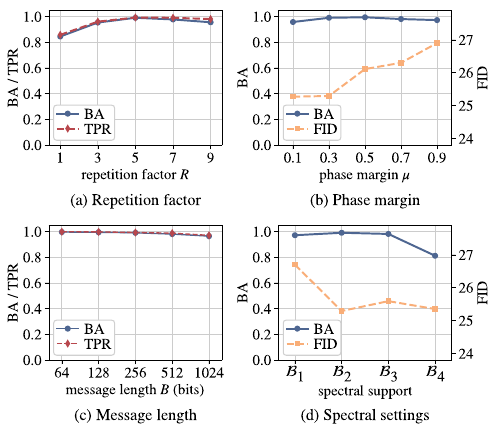}
\caption{Ablation studies on COCO with SD~2.1. (a) BA and TPR as the repetition factor $R$ varies. (b) BA and FID as the phase margin $\mu$ varies. (c) BA and TPR for different message lengths $B$, with at most $1{,}280$ embedding sites. (d) BA and FID for four frequency ranges. BA and TPR are averaged over nine fixed image distortions, while FID is measured on clean images. The defaults are $R=5$, $\mu=0.3$, $B=256$, and $\mathcal{B}_2$.}
\label{fig:ablation}
\end{figure}

\paragraph{Ablation on rotation synchronization.}
Table~\ref{tab:sync} evaluates rotation synchronization on COCO with SD~2.1. Without correction, rotation displaces the keyed frequency pairs and BA falls to chance level at every tested angle. Rotation search realigns these positions before decoding and keeps BA at or above $0.989$. Across angles sampled from $[-90^\circ,90^\circ]$, the estimated angle is within $1^\circ$ for $96.8\%$ of images.

\begin{table}[!t]
\centering
\small
\begin{tabular*}{\columnwidth}{@{\extracolsep{\fill}}lcccc@{}}
\toprule
\multirow{2}{*}{Attack}
& \multicolumn{2}{c}{BA}
& \multicolumn{2}{c}{TPR} \\
\cmidrule(lr){2-3}
\cmidrule(lr){4-5}
& $\mathcal{G}{=}\{\mathrm{id}\}$
& $\mathcal{G}_{\mathrm{rot}}$
& $\mathcal{G}{=}\{\mathrm{id}\}$
& $\mathcal{G}_{\mathrm{rot}}$ \\
\midrule
$|\vartheta|=9^\circ$  & 0.512 & 0.999 & 0.020 & 1.000 \\
$|\vartheta|=27^\circ$ & 0.506 & 0.996 & 0.012 & 0.999 \\
$|\vartheta|=45^\circ$ & 0.503 & 0.993 & 0.010 & 0.998 \\
$|\vartheta|=75^\circ$ & 0.501 & 0.989 & 0.008 & 0.993 \\
\midrule
\multicolumn{5}{@{}c}{Rotation estimation within $1^\circ$: $96.8\%$} \\
\bottomrule
\end{tabular*}
\caption{Watermark recovery under image rotation on COCO with SD~2.1. $\mathcal{G}=\{\mathrm{id}\}$ applies no rotation correction, whereas $\mathcal{G}_{\mathrm{rot}}$ searches a fixed set of candidate inverse rotations.}
\label{tab:sync}
\end{table}

\paragraph{Ablation on parameters.}
Figure~\ref{fig:ablation} varies $R$, $\mu$, $B$, and $\mathcal{B}$ one at a time on COCO with SD~2.1. BA and TPR peak at $R=5$. Setting $\mu=0.5$ slightly raises BA but also raises FID; larger margins lower BA. With at most $1{,}280$ sites, BA and TPR remain stable through $B=256$ and fall for longer messages as $R$ decreases. Among four frequency ranges, $\mathcal{B}_2$ gives the highest BA and lowest FID. Appendix Sec.~D.3--D.5 report the full parameter, DDIM sampling-setting, and message-length results.

\section{Discussion and Limitations}

Our binomial-null guarantee depends on the tested image being independent of the secret key. Under this condition, the bit-match count follows the same null even after rotation search; attacks may increase the miss rate but do not require threshold recalibration. The prior-invariance guarantee is key-averaged; for a fixed deployment key, the watermark remains in the keyed relative phases (Appendix Sec.~D.7). Recovery assumes that generation and inversion produce similar phase changes at paired frequencies (Figure~\ref{fig:phase_recovery}); transformations that inversion cannot approximate or key-agnostic attacks that broadly perturb the known embedding band may prevent recovery (Appendix Sec.~C.5). The method requires a real-valued Gaussian latent and deterministic inversion; we validate DDIM, Euler, and RF-Solver, while one-step distilled generators require a separate inversion method.

\section{Conclusion}

We introduce Hilbert Watermarking, a training-free method encoding multi-bit messages in the phase differences of sparse paired Fourier coefficients without changing their magnitudes. Hilbert ordering selects adjacent pairs whose similar inversion-induced phase changes largely cancel, while stratified repetition with median decoding and rotation synchronization improve recovery under transformations. We establish recovery conditions and an exact binomial verification threshold. Across diffusion backbones and samplers, it preserves generative fidelity and achieves accurate verification and recovery under common and advanced attacks.

\bibliography{References}

\clearpage
\appendix

\noindent\textbf{Appendix organization.}
Appendices~\ref{app:method_details} and~\ref{app:proofs} give implementation details, algorithms, and proofs. Appendix~\ref{app:evaluation_protocol} specifies the evaluation protocol, Appendix~\ref{app:additional_experiments} reports extended DDIM results, and Appendix~\ref{app:generalizability} evaluates transfer beyond DDIM.

\section{Method and Implementation Details}
\label{app:method_details}

\subsection{Fourier Band and Site Construction}

\paragraph{Embedding band.}
Phase sites are selected from a mid-to-high-frequency annulus in the Fourier transform of the initial noise. This excludes low frequencies that strongly affect coarse image structure and the outermost high-frequency modes that are recovered less reliably by inversion. For a frequency $\omega=(\omega_1,\omega_2)$ on the native, unshifted $H\times W$ Fourier grid, let $d_H(\omega_1)=\min\{\omega_1,H-\omega_1\}$ and $d_W(\omega_2)=\min\{\omega_2,W-\omega_2\}$ denote the wrapped distances to the zero-frequency coordinate. We define the radius normalized by the grid dimensions as
\begin{equation}
\rho_{H,W}(\omega)=
\left[
\left(\frac{d_H(\omega_1)}{H}\right)^2+
\left(\frac{d_W(\omega_2)}{W}\right)^2
\right]^{1/2}
\label{eq:normalized_radius}
\end{equation}
The embedding band is
\begin{equation}
\begin{aligned}
\mathcal{B}_{H,W}
  &=\{\omega:\rho_{\mathrm{lo}}\le\rho_{H,W}(\omega)
                  \le\rho_{\mathrm{hi}}\},\\
(\rho_{\mathrm{lo}},\rho_{\mathrm{hi}})
  &=\left(\frac{3}{16},\frac{9}{16}\right).
\end{aligned}
\label{eq:usable_band}
\end{equation}
These are the cutoffs written $\mathcal{B}_2=[3/16,9/16]$ in the main text, and we abbreviate $\mathcal{B}=\mathcal{B}_{H,W}$. Both frequencies of a candidate frequency pair must lie in the band. On a square $N\times N$ grid the cutoffs correspond to Euclidean bin radii $[3N/16,9N/16]$, namely $[12,36]$ at $N=64$ and $[24,72]$ at $N=128$.

\paragraph{Site sampling.}
Section~\ref{sec:support} yields $N_{\mathrm{pair}}$ adjacent frequency pairs in Hilbert order, and the key draws $K=B/C$ of them from each stratum of \eqref{eq:hilbert_strata}. Embedding therefore uses $M_{\mathrm{pair}}=RK$ frequency pairs and $M=CM_{\mathrm{pair}}=RB$ phase sites, which is feasible whenever $N_{\mathrm{pair}}\ge M_{\mathrm{pair}}$ because $\min_r|I_r|=\lfloor N_{\mathrm{pair}}/R\rfloor$. The band and adjacency filters leave $N_{\mathrm{pair}}=797$ candidates at $64\times64$ and $3240$ at $128\times128$, so the default $M_{\mathrm{pair}}=320$ occupies $40\%$ and $10\%$ of them. The Hilbert rank is computed on the smallest $2^L\times2^L$ grid with $2^L\ge\max\{H,W\}$, skipping padded cells; the band, Hermitian conjugacy, and grid adjacency are defined on the native $H\times W$ grid.

\subsection{Fourier and Hermitian Implementation}
\label{app:conjugate}

\begin{figure}[tb]
\centering
\includegraphics[width=0.98\columnwidth]{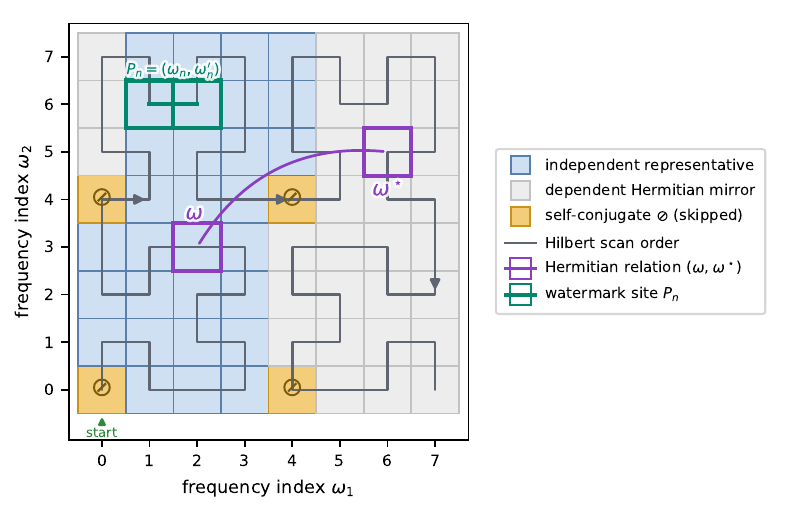}
\caption{Hermitian-reduced Hilbert support on an $8\times8$ Fourier grid. The scan retains one representative from each non-self-conjugate pair and skips the four self-conjugate modes. Purple marks a dependent Hermitian mirror; green marks the two adjacent representatives forming a site $P_n$.}
\label{fig:hilbert_support_8x8}
\end{figure}

\paragraph{Representatives.}
Because $\mathbf{z}_T$ is real, its 2-D Fourier transform $\mathbf{Z}$ is Hermitian,
\begin{equation}
\omega^\star=(-\omega_1\bmod H,\,-\omega_2\bmod W),
\label{eq:conjugate_freq}
\end{equation}
where $\omega=(\omega_1,\omega_2)$ is an index on the Fourier grid. Thus
\begin{equation}
\mathbf{Z}_c(\omega^\star)=\overline{\mathbf{Z}_c(\omega)},
\label{eq:hermitian}
\end{equation}
and a conjugate pair $\{\omega,\omega^\star\}$ contains one independent complex value. A self-conjugate frequency $\omega=\omega^\star$, namely the DC mode and the Nyquist modes when $H,W$ are even, has a purely real coefficient and is skipped, so every representative has a distinct conjugate partner. Sorting the remaining frequencies by $\pi_L$ and keeping one element from each conjugate pair gives the ordered list $\Omega$ from which the sites of Section~\ref{sec:support} are formed; the two coefficients of a site are retained representatives at adjacent locations on the Fourier grid. Figure~\ref{fig:hilbert_support_8x8} visualizes the distinction between a dependent Hermitian mirror and the adjacent independent representatives used by an actual phase site.

\subsection{Relative-Phase Embedding, Synchronization, and Decoding}

\paragraph{Code implementation.}
The keyed code \eqref{eq:projection} is evaluated without phase unwrapping. Given Fourier coefficients $\mathbf{A}\in\mathbb{C}^{C\times H\times W}$, the unit phasor at site $j$ is
\[
y_j(\mathbf{A})=
\frac{\mathbf{A}_{c_j}(\omega_j')\overline{\mathbf{A}_{c_j}(\omega_j)}}
{|\mathbf{A}_{c_j}(\omega_j')|\,|\mathbf{A}_{c_j}(\omega_j)|}
=e^{\mathrm{i}\Delta_j(\mathbf{A})},
\]
and
\begin{equation}
q_j(\mathbf{A})=\operatorname{Re}\!\bigl( y_j(\mathbf{A})\,e^{-\mathrm{i}\phi_j}\bigr).
\label{eq:pair_correlation_expanded}
\end{equation}

\paragraph{Closed-form embedding rotation.}
Let $\Delta_j^{(0)}=\Delta_j(\mathbf{Z})$ be the relative phase before embedding. The margin \eqref{eq:quadrant} holds exactly on the arc centered at $\phi^{\mathrm{tgt}}_j=\phi_j+\pi\Ind{m_{b_j}=0}$ with half-width $w_\mu=\arccos\mu$. With the wrapped phase error $e_j=\operatorname{wrap}(\Delta_j^{(0)}-\phi^{\mathrm{tgt}}_j)\in(-\pi,\pi]$ and $[x]_+=\max(x,0)$, the smallest rotation that reaches the arc is
\begin{equation}
\psi_j=-\operatorname{sign}(e_j)\,[\,|e_j|-w_\mu\,]_+,
\label{eq:rotation_angle}
\end{equation}
applied to the partner coefficient and mirrored to its conjugate:
\begin{align}
\widetilde{\mathbf{Z}}_{c_j}(\omega_j')
&=\mathbf{Z}_{c_j}(\omega_j')\,e^{\mathrm{i}\psi_j},
\label{eq:embed_rotation}\\
\widetilde{\mathbf{Z}}_{c_j}({\omega_j'}^{\star})
&=\overline{\widetilde{\mathbf{Z}}_{c_j}(\omega_j')}.
\label{eq:conjugate_update}
\end{align}
The mirror keeps $\widetilde{\mathbf{Z}}$ Hermitian, so $\IFFT(\widetilde{\mathbf{Z}})$ is real.

\paragraph{Rotation grid.}
We use
\begin{equation}
\mathcal{G}_{\mathrm{rot}} =\{g_\vartheta:\vartheta=-90^\circ,-89^\circ,\ldots,90^\circ\},
\label{eq:rotation_grid}
\end{equation}
which contains 181 center-preserving rotations, each applied as a bilinear inverse rotation on the native latent canvas with zero padding and no expansion; the identity grid is used only in the synchronization ablation. The largest sampled radial distance is $d_{\max}=N\rho_{\mathrm{hi}}=9N/16$. The nearest grid angle leaves at most a $0.5^\circ$ residual, moving an outer-band coordinate by at most $2d_{\max}\sin(0.25^\circ)$: approximately $0.31$ Fourier bin at $N=64$ and $0.63$ bin at $N=128$.

\paragraph{Median convention.}
Ordering $\{v_j:j\in\mathcal{J}_i\}$ as $v_{i,(1)}\le\cdots\le v_{i,(R)}$, we use
\begin{equation}
\Lambda_i=
\begin{cases}
v_{i,((R+1)/2)}, & R\text{ odd},\\
\tfrac12\bigl(v_{i,(R/2)}+v_{i,(R/2+1)}\bigr), & R\text{ even},
\end{cases}
\label{eq:median_convention}
\end{equation}
and decode $\widehat m_i=\Ind{\Lambda_i>0}$. The convention is odd-symmetric, $\operatorname{median}_j(-v_j)=-\operatorname{median}_j(v_j)$, which Propositions~\ref{prop:median} and~\ref{prop:validity} both use.

\subsection{Algorithms}
\label{app:algorithms}

Algorithm~\ref{alg:support} builds the keyed sites $\mathcal{J}$ from the secret key. Algorithm~\ref{alg:embed} embeds a message at these sites and outputs the watermarked image $\mathbf{x}$. Algorithm~\ref{alg:decode} takes a candidate image $\mathbf{x}'$, such as an attacked copy of $\mathbf{x}$, and decodes and verifies it at the same sites. Domain-separated key streams control frequency-pair sampling ($\operatorname{Sample}$), bit assignment ($\operatorname{Perm}$), and the phase offsets $\phi_j=\Phi_k(j)\in[0,2\pi)$, so the offsets of the $C$ phase sites that share a frequency pair are independent.

\begin{algorithm}[tb]
\caption{\textsc{Support}: Keyed Stratified Sites}
\label{alg:support}
\footnotesize
\begin{algorithmic}[1]
\REQUIRE key $k$, latent shape $(C,H,W)$, message length $B$ with $C\mid B$, repetitions $R$, frequency band $\mathcal{B}$
\ENSURE keyed sites $\mathcal{J}=\{1,\ldots,RB\}$
\STATE \textit{/* Adjacent frequency pairs in Hilbert order */}
\STATE $L\gets\lceil\log_2\max\{H,W\}\rceil$ \COMMENT{smallest enclosing Hilbert grid}
\STATE $\Omega\gets\operatorname{sort}_{\pi_L}\{\omega\in\mathcal{B}:\pi_L(\omega)<\pi_L(\omega^\star)\}$
\STATE $P^{\mathrm{raw}}\gets[(\Omega_{2n},\Omega_{2n+1})]_{n=0}^{\lfloor|\Omega|/2\rfloor-1}$
\STATE $P\gets[(\omega,\omega')\in P^{\mathrm{raw}}:\|\omega'-\omega\|_1=1]$;\; $N_{\mathrm{pair}}\gets|P|$
\STATE $K\gets B/C$ \COMMENT{pairs selected per stratum}
\STATE \textbf{assert} $N_{\mathrm{pair}}\ge RK$ \COMMENT{enough pairs in every stratum}
\STATE \textit{/* Stratified keyed assignment */}
\STATE $(\beta_1,\ldots,\beta_B)\gets\operatorname{Perm}_{k}(\{1,\ldots,B\})$
\FOR{$r=0,\ldots,R-1$}
  \STATE $I_r\gets[\lfloor rN_{\mathrm{pair}}/R\rfloor,\lfloor(r+1)N_{\mathrm{pair}}/R\rfloor)$
  \STATE $(n_{r,1},\ldots,n_{r,K})\gets\operatorname{sort}(\operatorname{Sample}_{k,r}(I_r,K))$
  \FOR{$c=1,\ldots,C$}
    \STATE $\mathcal{U}_{r,c}\gets\{\beta_i:i+r\equiv c\pmod{C}\}$ \COMMENT{$|\mathcal{U}_{r,c}|=K$}
    \STATE $(b_{r,c,1},\ldots,b_{r,c,K})\gets\operatorname{Perm}_{k,r,c}(\mathcal{U}_{r,c})$
    \FOR{$\kappa=1,\ldots,K$}
      \STATE $j\gets rB+(c-1)K+\kappa$ \COMMENT{global site index}
      \STATE $(\omega_j,\omega_j')\gets P_{n_{r,\kappa}}$;\; $(c_j,b_j,\phi_j)\gets(c,b_{r,c,\kappa},\Phi_k(j))$
    \ENDFOR
  \ENDFOR
\ENDFOR
\STATE \Return $\mathcal{J}$ with $(\omega_j,\omega_j',c_j,b_j,\phi_j)_{j\in\mathcal{J}}$
\end{algorithmic}
\end{algorithm}

\begin{algorithm}[tb]
\caption{\textsc{Embed}: Keyed Relative-Phase Embedding}
\label{alg:embed}
\footnotesize
\begin{algorithmic}[1]
\REQUIRE keyed sites $\mathcal{J}$ from Algorithm~\ref{alg:support}, initial noise $\mathbf{z}_T$, message $\mathbf{m}\in\{0,1\}^B$, prompt $\mathbf{c}$, sampler $G_\theta$, margin $\mu$
\ENSURE watermarked image $\mathbf{x}$
\STATE \textit{/* Minimum relative-phase rotation */}
\STATE $\mathbf{Z}\gets\FFT(\mathbf{z}_T)$;\; $\widetilde{\mathbf{Z}}\gets\mathbf{Z}$
\FOR{each site $j\in\mathcal{J}$}
  \STATE $\phi^{\mathrm{tgt}}_j\gets\phi_j+\pi\Ind{m_{b_j}=0}$ \COMMENT{target phase for the bit}
  \STATE $e_j\gets\operatorname{wrap}(\Delta_j(\mathbf{Z})-\phi^{\mathrm{tgt}}_j)$ \COMMENT{wrapped phase error}
  \STATE $\psi_j\gets-\operatorname{sign}(e_j)[|e_j|-\arccos\mu]_+$
  \STATE $\widetilde{\mathbf{Z}}_{c_j}(\omega_j')\gets\mathbf{Z}_{c_j}(\omega_j')e^{\mathrm{i}\psi_j}$
  \STATE $\widetilde{\mathbf{Z}}_{c_j}({\omega_j'}^\star)\gets\overline{\widetilde{\mathbf{Z}}_{c_j}(\omega_j')}$ \COMMENT{restore Hermitian symmetry}
\ENDFOR
\STATE \textit{/* Image generation */}
\STATE $\widetilde{\mathbf{z}}_T\gets\IFFT(\widetilde{\mathbf{Z}})$
\STATE \Return $\mathbf{x}=G_\theta(\widetilde{\mathbf{z}}_T,\mathbf{c})$
\end{algorithmic}
\end{algorithm}

\begin{algorithm}[tb]
\caption{\textsc{DecodeVerify}: Recovery and Verification}
\label{alg:decode}
\footnotesize
\begin{algorithmic}[1]
\REQUIRE keyed sites $\mathcal{J}$ from Algorithm~\ref{alg:support}, candidate image $\mathbf{x}'$, \mbox{reference $\mathbf{m}^\star$}, inversion $\mathcal{I}_\theta$, rotations $\mathcal{G}$, threshold $\tau_\alpha$
\ENSURE decision $\mathsf{Ver}$, recovered message $\widehat{\mathbf{m}}\in\{0,1\}^B$
\STATE \textit{/* Inversion and message-independent synchronization */}
\STATE $\widehat{\mathbf{z}}_T\gets\mathcal{I}_\theta(\mathbf{x}',\mathbf{c}_\varnothing)$ \COMMENT{estimate the initial noise}
\FOR{$g\in\mathcal{G}$}
  \STATE $\widehat{\mathbf{Z}}^{(g)}\gets\FFT(g^{-1}\!\cdot\widehat{\mathbf{z}}_T)$
  \STATE $\mathcal{S}(g)\gets\sum_{c=1}^{C}\bigl|\sum_{j:c_j=c}e^{-\mathrm{i}2\phi_j}y_j(\widehat{\mathbf{Z}}^{(g)})^2\bigr|$
\ENDFOR
\STATE $g^\star\gets\arg\max_{g\in\mathcal{G}}\mathcal{S}(g)$;\; $\widehat{\mathbf{Z}}\gets\widehat{\mathbf{Z}}^{(g^\star)}$
\STATE \textit{/* Median decoding and verification */}
\FOR{$i=1,\ldots,B$}
  \STATE $\Lambda_i\gets\operatorname{median}\{q_j(\widehat{\mathbf{Z}}):b_j=i\}$
  \STATE $\widehat m_i\gets\Ind{\Lambda_i>0}$
\ENDFOR
\STATE $\mathrm{BA}\gets B^{-1}\sum_{i=1}^{B}\Ind{\widehat m_i=m_i^\star}$ \COMMENT{bit accuracy}
\STATE $\mathsf{Ver}\gets\Ind{\mathrm{BA}\ge\tau_\alpha}$ \COMMENT{verify at the target FPR}
\STATE \Return $(\mathsf{Ver},\widehat{\mathbf{m}})$
\end{algorithmic}
\end{algorithm}

\section{Theoretical Analysis and Proofs}
\label{app:proofs}

Every statement is conditional on the accepted candidate pairs and strata, and the randomness is over the initial noise $\mathbf{z}_T$ and the key $k$.

\subsection{Distribution and Perturbation Analysis}

\begin{proposition}[Key-averaged prior invariance]
\label{prop:invariance}
Model the offsets $\phi_j$ as i.i.d.\ uniform on $[0,2\pi)$, independent of $\mathbf{z}_T$ and of the site selection. Then embedding preserves the prior exactly, $\widetilde{\mathbf{z}}_T\overset{d}{=}\mathbf{z}_T \sim\mathcal{N}(\mathbf{0},\mathbf{I})$.
\end{proposition}

\begin{proof}
Condition on the selected sites. Because $\mathbf{z}_T$ is i.i.d.\ Gaussian, the retained Hermitian representatives of $\mathbf{Z}$ are independent circularly symmetric complex Gaussians. At site $j$, the embedding rotation \eqref{eq:rotation_angle} is $\psi_j=-\operatorname{sign}(e_j)[\,|e_j|-w_\mu\,]_+$ with $e_j=\operatorname{wrap}(\Delta_j(\mathbf{Z})-\phi^{\mathrm{tgt}}_j)$. Since $\phi^{\mathrm{tgt}}_j=\phi_j+\pi\Ind{m_{b_j}=0}$ is a $\pi$ shift of a uniform variable, it is uniform and independent of everything else, so the collection $\{e_j\}$ is i.i.d.\ uniform on $(-\pi,\pi]$ and independent of $\mathbf{Z}$. Conditional on $\{e_j\}$, every $\psi_j$ is a constant, so embedding applies a fixed phase rotation to each partner coefficient and its Hermitian mirror, and fixed phase rotations preserve the law of independent circularly symmetric coefficients. Hence $\widetilde{\mathbf{Z}}\overset{d}{=}\mathbf{Z}$ conditionally on $\{e_j\}$, and therefore unconditionally; applying the inverse FFT gives $\widetilde{\mathbf{z}}_T\overset{d}{=}\mathbf{z}_T$.
\end{proof}

\paragraph{Fixed key.}
For a fixed key, $\phi^{\mathrm{tgt}}_j$ is constant and $\psi_j$ is a function of the relative phase $\Delta_j(\mathbf{Z})$ alone. This relative phase is uniform and independent of the partner coefficient $\mathbf{Z}_{c_j}(\omega_j')$, so the partner is rotated by an independent angle and keeps its circularly symmetric Gaussian law. Every Fourier coefficient of $\widetilde{\mathbf{z}}_T$ therefore has the same marginal distribution as under the prior, and the watermark resides only in the joint phase of each selected pair.

\paragraph{Perturbation cost.}
Embedding only rotates phases, so
$|\widetilde{\mathbf{Z}}_c(\omega)|=|\mathbf{Z}_c(\omega)|$ for all $c$ and
$\omega$, and Parseval's identity gives
\begin{equation}
\|\widetilde{\mathbf{z}}_T\|=\|\mathbf{z}_T\|
\label{eq:energy_preserve}
\end{equation}
in every realization. The displacement of a single coefficient is
$|\widetilde{\mathbf{Z}}_{c_j}(\omega_j')-\mathbf{Z}_{c_j}(\omega_j')|
=2|\mathbf{Z}_{c_j}(\omega_j')|\,|\sin(\psi_j/2)|$. Writing
$D_j$ for its square and using that $e_j$ is uniform on
$(-\pi,\pi]$ and independent of the magnitudes,
\begin{equation}
\mathbb{E}[D_j]=\mathbb{E}\bigl[|\mathbf{Z}_{c_j}(\omega_j')|^2\bigr]\,
\frac{2}{\pi}\bigl[(\pi-w_\mu)-\sin w_\mu\bigr].
\label{eq:perturb_energy}
\end{equation}
This cost increases with $\mu$, the fidelity side of the trade-off ablated in
Figure~\ref{fig:ablation}(b).

\subsection{Synchronization Statistic}

\begin{proposition}[Bit removal and coherence of the synchronization statistic]
\label{prop:sync}
Let $\chi_j=\operatorname{wrap}(\Delta_j(\widetilde{\mathbf{Z}}) -\phi^{\mathrm{tgt}}_j)$ denote the residual embedding error at site $j$, and let $M=RB$ be the number of phase sites. \textnormal{(i)} For every site, $e^{ \mathrm{i}2\phi_j}y_j(\widetilde{\mathbf{Z}})^2=e^{\mathrm{i}2\chi_j}$, which does not depend on the message bit $m_{b_j}$; the statistic \eqref{eq:sync_score} is therefore message independent. \textnormal{(ii)} Under the offset model of Proposition~\ref{prop:invariance}, $\chi_j=\operatorname{clamp}(e_j,-w_\mu,w_\mu)$ and
\begin{equation}
\mathbb{E}\bigl[e^{\mathrm{i}2\chi_j}\bigr]=\kappa_2(\mu)
=\frac{\sin(2w_\mu)}{2\pi}+\frac{\pi-w_\mu}{\pi}\cos(2w_\mu),
\label{eq:sync_coherence}
\end{equation}
so the statistic evaluated on the embedded coefficients satisfies $\mathbb{E}[\mathcal{S}]\ge M\,|\kappa_2(\mu)|$. \textnormal{(iii)} If at an alignment $g$ the recovered relative phases $\{\Delta_j(\widehat{\mathbf{Z}}^{(g)})\}$ are independent of the offsets $\{\phi_j\}$, then
\begin{equation}
\mathbb{E}\bigl[\mathcal{S}(g)\bigr]\le\sqrt{CM}.
\label{eq:sync_incoherent}
\end{equation}
\end{proposition}

\begin{proof}
(i) By \eqref{eq:rotation_angle} the embedded relative phase is
$\Delta_j(\widetilde{\mathbf{Z}})=\phi^{\mathrm{tgt}}_j+\chi_j$, and
$\phi^{\mathrm{tgt}}_j=\phi_j+\pi\Ind{m_{b_j}=0}$, so
$2(\Delta_j(\widetilde{\mathbf{Z}})-\phi_j)
=2\chi_j+2\pi\Ind{m_{b_j}=0}\equiv2\chi_j\pmod{2\pi}$.
(ii) The rotation \eqref{eq:rotation_angle} moves the relative phase to the
nearest point of the arc of half-width $w_\mu$, so
$\chi_j=e_j$ when $|e_j|\le w_\mu$ and $\chi_j=\operatorname{sign}(e_j)w_\mu$
otherwise. With $e_j$ uniform on $(-\pi,\pi]$ the law of $\chi_j$ is symmetric,
the imaginary part vanishes, and
\[
\mathbb{E}[\cos2\chi_j]=\frac{1}{2\pi}
\Bigl[\int_{-w_\mu}^{w_\mu}\!\!\cos(2u)\,\mathrm{d}u
+(2\pi-2w_\mu)\cos(2w_\mu)\Bigr],
\]
which is \eqref{eq:sync_coherence}. Each channel carries $M/C$ sites, so by
Jensen's inequality for the modulus
$\mathbb{E}[\mathcal{S}]\ge\sum_{c=1}^{C}
\bigl|\mathbb{E}\sum_{j:c_j=c}e^{\mathrm{i}2\chi_j}\bigr|=M|\kappa_2(\mu)|$.
(iii) Write $W_c=\sum_{j:c_j=c}e^{-\mathrm{i}2\phi_j}u_j$ with
$u_j=y_j(\widehat{\mathbf{Z}}^{(g)})^2$ of unit modulus and independent of the
offsets. Distinct sites carry independent uniform offsets, so
$\mathbb{E}[e^{-\mathrm{i}2(\phi_j-\phi_{j'})}]=0$ for $j\ne j'$ and
$\mathbb{E}|W_c|^2=M/C$. Jensen's inequality gives
$\mathbb{E}|W_c|\le\sqrt{M/C}$, and summing over the $C$ channels gives
\eqref{eq:sync_incoherent}.
\end{proof}

At the default $B=256$, $C=4$, $R=5$, and $\mu=0.3$, we have $M=1280$ and
$\kappa_2=-0.398$, so the aligned lower bound $M|\kappa_2|\approx510$ exceeds
the incoherent upper bound $\sqrt{CM}\approx72$ by a factor of seven. The
aligned bound vanishes with $\kappa_2$ near $\mu\approx0.63$, consistent with
the lower bit accuracy at large margins in Figure~\ref{fig:ablation}(b).

\subsection{Hilbert Traversal and Locality}

\begin{lemma}[Traversal structure]
\label{lem:hilbert}
For every $L\ge1$, the map $h_L$ defined in Section~\ref{sec:hilbert_curve}
satisfies:
\textnormal{(i)} $h_L$ is a bijection onto the $2^L\times2^L$ grid;
\textnormal{(ii)} $h_L(0)=(0,0)$, $h_L(4^L-1)=(2^L-1,0)$, and
$\|h_L(t{+}1)-h_L(t)\|_1=1$ for all $0\le t<4^L-1$;
\textnormal{(iii)} for every $0\le\ell\le L$, the image under $h_L$ of each
aligned interval of length $4^{L-\ell}$, one whose endpoints are multiples of
$4^{L-\ell}$, is an axis-aligned dyadic sub-square of side $2^{L-\ell}$, on
which $h_L$ restricts to an isometric copy of $h_{L-\ell}$, with $h_0$ the
one-cell map.
\end{lemma}

\begin{proof}
Induction on $L$; all three claims hold for $h_1$ by inspection.
Assume them for $h_L$.
Each case map in \eqref{eq:hilbert_recursion} is a grid isometry, a
reflection or a translation, sending $\{0,\ldots,n_L-1\}^2$ onto one quadrant
of the doubled grid; the four quadrants are disjoint, so $h_{L+1}$ is a
bijection, giving (i).
Isometries preserve unit steps, so adjacency holds inside each copy.
At the three junctions, the inductive endpoints of (ii) give
$h_{L+1}(4^L{-}1)=(0,n_L{-}1)$ next to $h_{L+1}(4^L)=(0,n_L)$,
$h_{L+1}(2\cdot4^L{-}1)=(n_L{-}1,n_L)$ next to
$h_{L+1}(2\cdot4^L)=(n_L,n_L)$, and
$h_{L+1}(3\cdot4^L{-}1)=(2n_L{-}1,n_L)$ next to
$h_{L+1}(3\cdot4^L)=(2n_L{-}1,n_L{-}1)$, each pair at $\ell_1$-distance one,
while the case maps at $p=0$ and $p=3$ give $h_{L+1}(0)=(0,0)$ and
$h_{L+1}(4^{L+1}{-}1)=(2n_L{-}1,0)$, giving (ii).
For (iii), the case $\ell=0$ is the whole grid.
For $\ell\ge1$, an aligned interval of length $4^{(L+1)-\ell}$ lies inside a
single quadrant interval $[p4^L,(p{+}1)4^L)$, on which $h_{L+1}$ equals a
fixed grid isometry composed with $h_L$; the interval is aligned of length
$4^{L-(\ell-1)}$ for $h_L$, so by induction its $h_L$-image is an aligned
dyadic sub-square carrying an isometric copy of $h_{(L+1)-\ell}$, and the
case maps send aligned dyadic sub-squares to aligned dyadic sub-squares.
\end{proof}

\begin{corollary}[Segment locality]
\label{cor:locality}
Any contiguous index interval of length $n\ge1$ is mapped by $h_L$ into the
union of at most two edge-adjacent, axis-aligned dyadic squares of side less
than $2\sqrt{n}$. Any two of its images are therefore less than $4\sqrt{n}$
apart in $\ell_\infty$ distance.
\end{corollary}

\begin{proof}
Let $\ell$ be the largest integer in $\{0,\ldots,L\}$ with $4^{L-\ell}\ge n$. Maximality gives $4^{L-\ell}<4n$ (trivially when $\ell=L$), so $2^{L-\ell}<2\sqrt{n}$. An interval of length $n\le4^{L-\ell}$ meets at most two consecutive aligned intervals of length $4^{L-\ell}$, and by Lemma~\ref{lem:hilbert}(iii) each maps into a dyadic square of side $2^{L-\ell}$. Two such intervals are joined by a unit step (Lemma~\ref{lem:hilbert}(ii)), so their squares share an edge and the union fits in a $2^{L-\ell}\times2^{L-\ell+1}$ rectangle.
\end{proof}

A stratum is a contiguous run of the Hilbert-ordered candidates. With $s$ the number of original ranks from its first anchor to its last, Corollary~\ref{cor:locality} confines these anchors to at most two edge-adjacent dyadic squares of side less than $2\sqrt{s}$, whether or not the stratum crosses a recursive-block boundary.

\paragraph{Comparison with other orderings.}
Z-order (Morton) traversal has the recursive squares of Lemma~\ref{lem:hilbert}(iii) but not the unit steps of (ii): ranks $2\cdot4^{L-1}-1$ and $2\cdot4^{L-1}$ are $2^L-1$ cells apart along one axis, so two consecutive ranks can span the grid. Row-major scanning takes unit steps inside a row, yet $s$ consecutive ranks in one row extend over $s-1$ cells. Neither property alone gives the $O(\sqrt{s})$ bound of Corollary~\ref{cor:locality}; the Hilbert curve has both. Table~\ref{tab:components} compares serialization orders on a fixed pool of adjacent frequency pairs: each ordering re-sorts the pool before stratification, whereas rebuilding the pairs along another traversal would change the pool itself.

\subsection{Recovery Under Inversion and Corruption}

\begin{theorem}[Margin recovery condition for adjacent pairs]
\label{thm:hilbert_neighbor_recovery}
For every phase site $j$, the construction of Section~\ref{sec:support} supplies a frequency pair $(\omega_j,\omega_j')$ with $\|\omega_j'-\omega_j\|_1=1$. Let
\begin{align}
\lambda_j
&=\operatorname{wrap}\!\left( \arg\widehat{\mathbf{Z}}_{c_j}(\omega_j) -\arg\widetilde{\mathbf{Z}}_{c_j}(\omega_j) \right),\\
\lambda_j'
&=\operatorname{wrap}\!\left(
\arg\widehat{\mathbf{Z}}_{c_j}(\omega_j')
-\arg\widetilde{\mathbf{Z}}_{c_j}(\omega_j')
\right)
\end{align}
be the phase changes introduced by generation and inversion at the two coefficients. If
\begin{equation}
\left|\operatorname{wrap}(\lambda_j'-\lambda_j)\right| <\arcsin\mu,
\label{eq:similar_phase_condition}
\end{equation}
then the recovered site score has the embedded sign, $\operatorname{sign}(q_j(\widehat{\mathbf{Z}}))=s_{b_j}$. Moreover, bit $i$ is decoded correctly if this condition holds for more than half of the sites in $\mathcal{J}_i$.
\end{theorem}

\begin{proof}
With $\phi^{\mathrm{tgt}}_j$ the target-arc center of Appendix~\ref{app:method_details}, the embedding margin \eqref{eq:quadrant} gives
\begin{equation}
\left|\operatorname{wrap}(\Delta_j(\widetilde{\mathbf{Z}})-\phi^{\mathrm{tgt}}_j)\right|
\leq\arccos\mu.
\end{equation}
The recovered relative phase differs from $\Delta_j(\widetilde{\mathbf{Z}})$ by $\operatorname{wrap}(\lambda_j'-\lambda_j)$. Under \eqref{eq:similar_phase_condition}, its circular distance from $\phi^{\mathrm{tgt}}_j$ is strictly smaller than $\arccos\mu+\arcsin\mu=\pi/2$. Hence the recovered score remains in the half-plane associated with $s_{b_j}$ and has the correct sign. If the condition holds at more than half of the sites assigned to bit $i$, a strict majority of its site scores have sign $s_i$. Their median therefore has sign $s_i$, and $\widehat m_i=m_i$.
\end{proof}

\paragraph{Channel model.}
Decomposing the drift of Theorem~\ref{thm:hilbert_neighbor_recovery} into a multiplicative gain and an additive residual identifies what the relative-phase code discards and why grid adjacency controls what remains.

\begin{proposition}[Gain cancellation and the cost of separation]
\label{prop:cancel}
Model generation followed by inversion as
\begin{equation}
\widehat{\mathbf{Z}}_c(\omega)=\mathsf{a}_c(\omega)\,
\widetilde{\mathbf{Z}}_c(\omega)+\mathsf{n}_c(\omega),
\label{eq:channel_model}
\end{equation}
with a complex gain $\mathsf{a}_c(\omega)$ and a residual
$\mathsf{n}_c(\omega)$, both independent of the key, and write
$\delta_j=\arg\mathsf{a}_{c_j}(\omega_j')-\arg\mathsf{a}_{c_j}(\omega_j)$
for the within-pair gain-phase differential. Suppose the residual satisfies
$|\mathsf{n}_{c_j}(\omega)|\le\sin(\varepsilon_{\mathrm{res}}/2)\,
|\mathsf{a}_{c_j}(\omega)\widetilde{\mathbf{Z}}_{c_j}(\omega)|$ at both
frequencies of every pair, for some $\varepsilon_{\mathrm{res}}<\pi$. Then, at
any site embedded with the margin \eqref{eq:quadrant},
\begin{equation}
\bigl|q_j(\widehat{\mathbf{Z}})
-\cos(\delta_j)\,q_j(\widetilde{\mathbf{Z}})\bigr|
\le|\sin \delta_j|+\varepsilon_{\mathrm{res}},
\label{eq:cancel_bound}
\end{equation}
so the gain modulus $|\mathsf{a}_{c_j}|$ leaves the code invariant. If moreover
$|\delta_j|\le\delta_0<\pi/2$ at every site, then
\begin{equation}
s_{b_j}\,q_j(\widehat{\mathbf{Z}})
\ \ge\ \mu\cos \delta_0-\sin \delta_0-\varepsilon_{\mathrm{res}}
\ =\ \mu-\varepsilon_0,
\label{eq:gamma_rec}
\end{equation}
where
$\varepsilon_0=\mu(1-\cos \delta_0)+\sin \delta_0+\varepsilon_{\mathrm{res}}$,
and every site carries its bit sign as soon as $\varepsilon_0<\mu$.
Finally, if the gain phase is $L_{\mathsf{a}}$-Lipschitz on the grid,
$|\arg\mathsf{a}_c(\omega)-\arg\mathsf{a}_c(\omega')|\le
L_{\mathsf{a}}\|\omega-\omega'\|_1$, then $\delta_0\le L_{\mathsf{a}}$ for the
adjacent pairs of Section~\ref{sec:support}, whereas a pair at separation
$\|\omega_j'-\omega_j\|_1=d$ admits only $\delta_0\le dL_{\mathsf{a}}$.
\end{proposition}

\begin{proof}
A residual bounded by $\sin(\varepsilon_{\mathrm{res}}/2)$ times the coefficient
modulus rotates that coefficient by at most
$\arcsin\sin(\varepsilon_{\mathrm{res}}/2)=\varepsilon_{\mathrm{res}}/2$, hence
moves $\Delta_j$ by at most $\varepsilon_{\mathrm{res}}$ and, the cosine being
$1$-Lipschitz, moves $q_j$ by at most $\varepsilon_{\mathrm{res}}$.
Ignoring the residual,
$\widehat{\mathbf{Z}}_{c_j}(\omega)=\mathsf{a}_{c_j}(\omega)
\widetilde{\mathbf{Z}}_{c_j}(\omega)$, whose modulus cancels in the unit
phasor $y_j$, so
$\Delta_j(\widehat{\mathbf{Z}})=\Delta_j(\widetilde{\mathbf{Z}})+\delta_j$ and
\begin{equation}
q_j(\widehat{\mathbf{Z}})
=\cos \delta_j\,q_j(\widetilde{\mathbf{Z}})
-\sin \delta_j\,\sin\bigl(\Delta_j(\widetilde{\mathbf{Z}})-\phi_j\bigr).
\end{equation}
Bounding the second term by $|\sin \delta_j|$ and adding the residual gives
\eqref{eq:cancel_bound}. Since $s_{b_j}q_j(\widetilde{\mathbf{Z}})\ge\mu$ by
\eqref{eq:quadrant} and $\cos \delta_j\ge\cos \delta_0>0$, we obtain
\eqref{eq:gamma_rec}. The Lipschitz claim follows from
$\|\omega_j'-\omega_j\|_1=1$.
\end{proof}

\begin{proposition}[Recovery under minority corruption]
\label{prop:median}
Fix a bit $i$ and suppose at most $N_i^{\mathrm{bad}}$ of its $R$ site scores are arbitrarily
corrupted within $[-1,1]$, while every remaining score $v_j$ satisfies
$s_iv_j\ge\gamma>0$. If $N_i^{\mathrm{bad}}<R/2$, then
$s_i\Lambda_i\ge\gamma$ and
$\widehat{m}_i=m_i$. Taking $N_i^{\mathrm{bad}}=0$ and
$\gamma=\mu-\varepsilon_0$ recovers the uncorrupted case of
Proposition~\ref{prop:cancel}.
\end{proposition}

\begin{proof}[Proof of Proposition~\ref{prop:median}]
Let $\bar v_j=s_iv_j$ for $j\in\mathcal{J}_i$. By the odd symmetry of the median
convention in \eqref{eq:median_convention},
\begin{equation}
\operatorname{median}_{j\in\mathcal{J}_i}\bar v_j
=s_i\operatorname{median}_{j\in\mathcal{J}_i}v_j=s_i\Lambda_i.
\end{equation}
At least $R-N_i^{\mathrm{bad}}$ of the $\bar v_j$ are at least $\gamma$. For odd
$R$, $N_i^{\mathrm{bad}}<R/2$ implies
$N_i^{\mathrm{bad}}\leq(R-1)/2$, so the $(R+1)/2$-th order statistic is at
least $\gamma$. For even $R$, it implies
$N_i^{\mathrm{bad}}\leq R/2-1$, so both middle order statistics are at least
$\gamma$. In either case, $s_i\Lambda_i\geq\gamma>0$,
and hence $\widehat m_i=m_i$.
\end{proof}

\subsection{False-Positive Validity}

\begin{proposition}[Verification validity]
\label{prop:validity}
Let the key $k$ be drawn independently of the candidate $\mathbf{x}'$, as for a watermark-free image or an image watermarked under a different key. Then, for every $\tau\in[0,1]$,
\begin{equation}
\Pr\nolimits_{k}\!\bigl[\mathrm{BA}(\mathbf{x}')\ge\tau\bigr]
=\sum_{a=\lceil\tau B\rceil}^B\binom{B}{a}2^{-B}.
\label{eq:fpr_binom}
\end{equation}
\end{proposition}

\begin{proof}[Proof of Proposition~\ref{prop:validity}]
Condition on $\mathbf{x}'$, the selected support, the channel
schedule, and the bit-to-site assignment, and use a fixed deterministic
tie-breaking rule for the maximization in \eqref{eq:sync}.
Since the key is independent of $\mathbf{x}'$, the offsets $\phi_j$ are i.i.d.\ uniform on $[0,2\pi)$
and independent of the recovered phases and of the conditioned key streams.
Every site score is $q_j=\cos(\Delta_j-\phi_j)$ with $\Delta_j$ fixed by the
conditioning, so $q_j=0$ only on a null set of offsets; hence
$\Pr_k[\Lambda_i\ne0\text{ for all }i]=1$, and we work on that event.
Fix a subset $S$ of bits and replace $\phi_j$ by $\phi_j+\pi\pmod{2\pi}$ at
every site carrying a bit of $S$; sites carry one bit each, so these sites are
disjoint from the rest. The map is measure preserving and leaves every
$e^{-\mathrm{i}2\phi_j}$ unchanged, so the synchronization score
\eqref{eq:sync_score} and therefore $g^\star$ are unchanged, while every
affected site score is negated. The median convention
\eqref{eq:median_convention} is odd, so each $\Lambda_i$ with $i\in S$ flips
sign and $\widehat m_i$ flips. The law of $\widehat{\mathbf{m}}$ is thus
invariant under complementing any subset of its coordinates, which forces it to
be uniform on $\{0,1\}^B$. Comparing it with the fixed $\mathbf{m}^\star$ gives
$B\,\mathrm{BA}(\mathbf{x}')\sim\operatorname{Binomial}(B,\tfrac12)$, which is
\eqref{eq:fpr_binom}.
\end{proof}

\section{Evaluation Protocol}
\label{app:evaluation_protocol}

\subsection{Models and Default Configuration}
Stable Diffusion~1.5/2.1 generate $512\times512$ images and SDXL generates $1024\times1024$ images, with the DDIM schedules and defaults of the main text. These defaults give $K=64$ frequency pairs per stratum, $M_{\mathrm{pair}}=320$ pairs, and $M=1280$ phase sites at both latent resolutions. Controlled studies use SD~2.1 unless stated otherwise.

\subsection{Baselines, Data, and Metrics}

\paragraph{Baseline configurations.}
Stable Signature uses its released extractor with $B=48$ and fine-tunes one VAE decoder per message and backbone on $1{,}000$ ImageNet~2014 validation images for $100$ steps with batch size $8$. For SDXL, GaussMarker's noise restorer is retrained on $128\times128$ signal maps. Latent baselines use each backbone's native grid, rescaled supports, and the common DDIM inversion schedule; unwatermarked images use matched prompts and seeds.

For Spherical Watermark \citep{hu2026spherical}, we use its configuration with $B=256$ and redundancy scale $1$. For a native latent with $CHW$ entries, the number of repetition blocks is $CHW/256-1$ and the rotation-block side length is $\sqrt{CHW}$; these values are $(63,128)$ for SD~1.5/2.1 and $(255,256)$ for SDXL.

Table~\ref{tab:regen} lists the message lengths used under regeneration and editing attacks, which add TrustMark~\citep{bui2025trustmark} and Robust-Wide~\citep{hu2024robustwide}. The main comparisons use $B=256$ or the native length of a fixed extractor. Table~\ref{tab:payload} compares watermark recovery under fixed attacks for $100$-bit messages. For the advanced attacks, GaussMarker embeds $100$ bits with its official dual-domain implementation, follows the up- and down-sampling in Appendix~B.2 of \citet{li2025gaussmarker,chen2025queen,chen2024high,chen2026hide}, and trains one noise restorer per watermark.

\paragraph{Datasets and metrics.}
Quantitative experiments use COCO~2017 captions unless stated otherwise. FID is computed against the $5{,}000$ real images from the COCO~2017 validation set, and CLIP cosine similarity is averaged over matched image--prompt pairs in each batch. Both are reported as the mean and sample standard deviation over ten batches. We report TPR@$1\%$FPR for verification and BA for recovery, averaged over five keys; Table~\ref{tab:regen} also reports the sample standard deviation.

\subsection{Sample Allocation and Statistics}
The evaluation pools are:
\begin{center}
\footnotesize
\setlength{\tabcolsep}{3pt}
\renewcommand{\arraystretch}{1.03}
\begin{tabularx}{\columnwidth}{@{}>{\raggedright\arraybackslash}Xcc@{}}
\toprule
Evaluation & Images & Allocation \\
\midrule
Baseline calibration & $5{,}000$/backbone & watermark-free \\
Final negative test & $10{,}000$/backbone & watermark-free \\
FID & $10\times5{,}000$ & $1{,}000$/key/batch \\
CLIP cosine & $10\times1{,}000$ & $200$/key/batch \\
Clean/fixed distortions & $1{,}000$ & $200$/key \\
Regeneration/re-encoding/editing & $500$ & $100$/key \\
Controlled BA/TPR & $1{,}000$ & $200$/key \\
Controlled FID & $2{,}500$ & $500$/key \\
\bottomrule
\end{tabularx}
\end{center}
Prompts, seeds, key assignments, image indices, and attack realizations are
matched across methods. Calibration, negative-test, and fidelity pools are
disjoint; the $500$-image advanced-attack set is nested in the fixed-attack
set, and controlled BA/TPR sets are nested in their FID sets. Each FID batch
is compared with the same $5{,}000$ COCO validation images. Under an attack,
both negative pools receive the same condition with fixed per-image
randomness.

\paragraph{Confidence intervals.}
Table~\ref{tab:ci} reports BA and TPR for Hilbert Watermarking on SD~2.1. Across the ten attacks, the $95\%$ confidence intervals are $[0.9902,0.9913]$ for overall BA and $[0.9914,0.9945]$ for overall TPR. For Hilbert minus GaussMarker, the paired image-bootstrap $95\%$ confidence intervals are $[0.0124,0.0136]$ for the difference in overall BA and $[0.0018,0.0042]$ for the difference in overall TPR.

\begin{table}[tb]
\centering
\footnotesize
\setlength{\tabcolsep}{2.5pt}
\renewcommand{\arraystretch}{1.03}
\begin{tabular*}{\columnwidth}{@{\extracolsep{\fill}}lcc@{}}
\toprule
Condition & BA & TPR \\
\midrule
Clean & 1.000 & 1.000 \\
JPEG & 0.995 & 0.998 \\
Random crop & 0.991 & 0.994 \\
Random drop & 0.984 & 0.982 \\
Gaussian blur & 0.995 & 0.999 \\
Median filter & 0.993 & 0.998 \\
Gaussian noise & 0.988 & 0.990 \\
S\&P noise & 0.990 & 0.994 \\
Resize & 0.992 & 0.996 \\
Brightness & 0.991 & 0.986 \\
Rotation & 0.989 & 0.993 \\
\midrule
\emph{Overall} & 0.991 & 0.993 \\
\bottomrule
\end{tabular*}
\normalsize
\caption{Watermark recovery on SD~2.1. TPR is measured at $1\%$ FPR. \emph{Overall} averages the nine fixed post-processing attacks and the $75^\circ$ rotation.}
\label{tab:ci}
\end{table}

\subsection{Verification Threshold and Calibration}
\label{app:verification_calibration_protocol}

\paragraph{Setting the verification threshold.}
For a key sampled independently of the candidate image,
Proposition~\ref{prop:validity} gives the matching-count null:
$B\,\mathrm{BA}(\mathbf{x}')\sim\operatorname{Binomial}(B,\tfrac12)$.
For a target false-positive rate $\alpha$, we set
\begin{equation}
\tau_\alpha=\frac{1}{B}\min\left\{a_0\in\{0,\ldots,B\}:
\sum_{a=a_0}^{B}\binom{B}{a}2^{-B}\le\alpha\right\}.
\label{eq:threshold_alpha}
\end{equation}
For $B=256$, the main TPR@$1\%$FPR evaluation uses
$\tau_{0.01}=148/256$, whose exact null probability is $7.31\times10^{-3}$.
The same rule gives $\tau_{10^{-6}}=167/256$, with null probability
$6.22\times10^{-7}$, as a stricter operating point.

\paragraph{Baseline calibration.}
At each backbone and evaluation condition, every baseline uses its native
detection score; the most permissive threshold with empirical FPR no greater
than $1\%$ is selected on the $5{,}000$-image calibration pool processed under
the same condition, then frozen and evaluated on the corresponding
$10{,}000$-image negative test pool.

\begin{figure}[tb]
\centering
\includegraphics[width=\columnwidth]{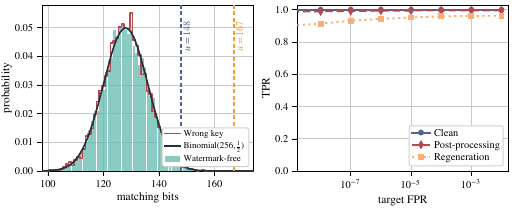}%
\caption{Verification calibration on SD~2.1. (a) Matching-bit distributions
for watermark-free images and wrong-key tests, with the exact binomial null.
Dashed lines mark the thresholds for target FPRs $10^{-2}$ and $10^{-6}$.
(b) TPR obtained by applying analytical thresholds for target FPRs from
$10^{-2}$ to $10^{-9}$.}

\label{fig:null_calibration}
\end{figure}

\paragraph{Empirical fixed-key null.}
We run the complete detector, including rotation search, on the $10{,}000$
watermark-free images and on watermarked images paired with independent wrong
keys. Figure~\ref{fig:null_calibration}(a) compares both matching-count
distributions with $\operatorname{Binomial}(256,\tfrac12)$, and
Figure~\ref{fig:null_calibration}(b) reports positive-image TPR at the
analytical thresholds \eqref{eq:threshold_alpha} for lower target FPRs.

\subsection{Attack Protocols}

\begin{figure*}[tb]
\centering
\includegraphics[width=0.98\textwidth]{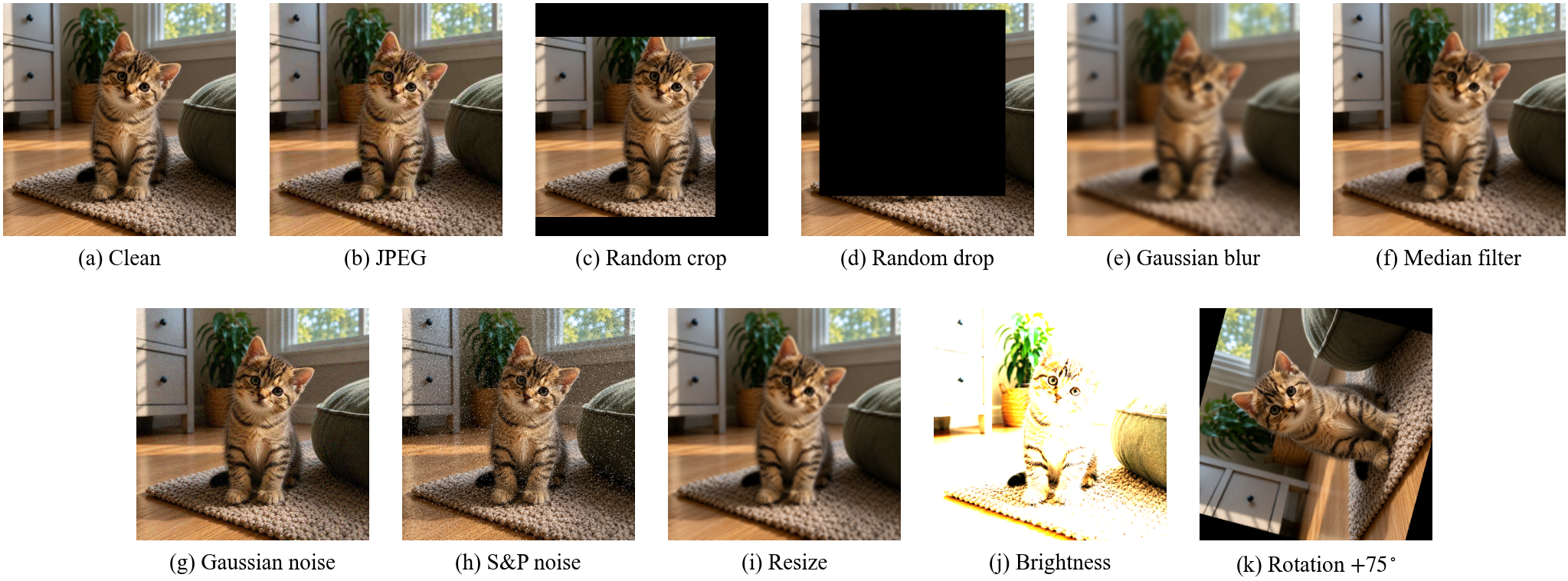}
\caption{Examples of the clean image and ten fixed attacks. Parameters follow
the fixed-distortion protocol; the rotation panel shows $+75^\circ$, while
evaluation samples the sign uniformly.}
\label{fig:attack_examples}
\end{figure*}

\paragraph{Fixed distortion protocol.}
The fixed attacks include the compression, resizing, blurring, and noise that images accumulate during real-world propagation; these degradations also weaken passive detectors of AI-generated images \citep{liu2026mirror,liu2026beyond,shen2025dino}.
Except for JPEG, attacks operate on RGB values in $[0,1]$ and clip their output
to this interval. JPEG uses Pillow encoding with 4:2:0 chroma subsampling.
Gaussian noise is i.i.d.\ per channel, Gaussian blur uses Pillow, and median
filtering uses an odd square window. Salt-and-pepper noise selects pixel
locations and sets half to zero and half to one across channels. Random crop
retains a uniformly located square and sets the exterior to zero, so the canvas
size and the coordinates of the retained pixels are unchanged; all crop results
use this masking, and crop-and-resize is not evaluated. Random drop
zeros a uniformly located square. Resize-and-restore uses bicubic downsampling
with antialiasing, and brightness multiplies RGB values before clipping.
Rotation uses bilinear interpolation, no canvas expansion, and black fill. The
fixed parameters appear in the table below.
Random attack seeds are independent of the generation seed and watermark key.

\begin{figure*}[tb]
\centering
\includegraphics[width=\textwidth]{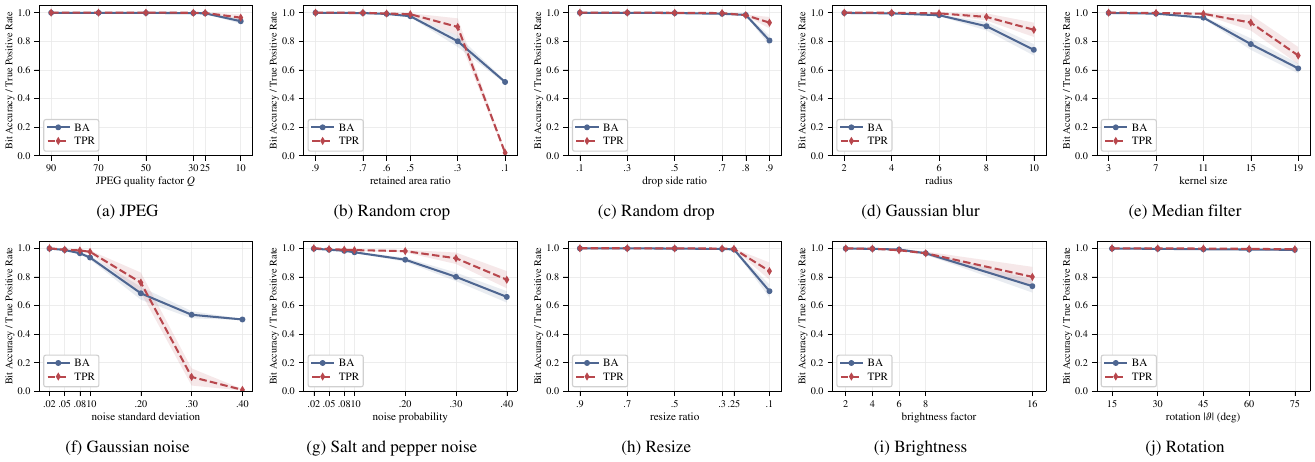}
\caption{Robustness across attack strengths. Panels (a)--(j) report BA and TPR as the strength of each attack changes. Curves show the mean over five keys.}
\label{fig:diagnostics}
\end{figure*}

\paragraph{Robustness across attack strengths.}
Following the intensity-study protocol of WAVES~\citep{an2024waves}, we vary
one transformation parameter at a time on the $1{,}000$-image SD~2.1 set, using
the values listed below; Figure~\ref{fig:diagnostics} reports BA and TPR at
each value. The \emph{Fixed} column gives the operating point used in
Table~\ref{tab:robust_main}.
\begin{center}
\footnotesize
\setlength{\tabcolsep}{3.0pt}
\renewcommand{\arraystretch}{1.04}
\begin{tabularx}{\columnwidth}{@{}l>{\centering\arraybackslash}Xc@{}}
\toprule
Attack parameter & Tested values & Fixed \\
\midrule
Crop area $a_c$ & $\{.9,.7,.6,.5,.3,.1\}$ & $.6$ \\
JPEG quality $Q$ & $\{90,70,50,30,25,10\}$ & $25$ \\
Drop side $d_{\mathrm{drop}}$ & $\{.1,.3,.5,.7,.8,.9\}$ & $.8$ \\
Gaussian-noise $\sigma$ & $\{.02,.05,.08,.10,.20,.30,.40\}$ & $.05$ \\
S\&P probability $p_{\mathrm{sp}}$ & $\{.02,.05,.08,.10,.20,.30,.40\}$ & $.05$ \\
Blur radius $d_{\mathrm{blur}}$ & $\{2,4,6,8,10\}$ & $4$ \\
Rotation & $|\vartheta|\in\{15,30,45,60,75\}^\circ$ & $75^\circ$ \\
Brightness factor $b$ & $\{2,4,6,8,16\}$ & $6$ \\
Median width $k_{\mathrm{med}}$ & $\{3,7,11,15,19\}$ & $7$ \\
Resize ratio $\varrho$ & $\{.9,.7,.5,.3,.25,.1\}$ & $.25$ \\
\bottomrule
\end{tabularx}
\end{center}
The crop side ratio is $\sqrt{a_c}$, while the dropped area fraction is
$d_{\mathrm{drop}}^2$.
Rotation signs are sampled uniformly.

\paragraph{Regeneration budgets.}
Following WAVES \citep{an2024waves}, Regen-Diff passes the image through Stable
Diffusion~1.4 without the source prompt at noising--denoising depths
$\{40,80,120,160,200\}$. Rinse-$2\times$Diff uses two passes with
$\{20,40,60,80,100\}$ steps per pass. Regen-VAE uses the
\texttt{bmshj2018} compressor at quality levels $1$ through $7$.

\paragraph{Editing budgets.}
Following W-Bench~\citep{lu2024wbench}, MagicBrush~\citep{zhang2023magicbrush},
UltraEdit~\citep{zhao2024ultraedit}, and
InstructPix2Pix~\citep{brooks2023instructpix2pix} operate at $512\times512$
for $50$ steps with image guidance
$1.5$ and text guidance in $\{5,6,7,8,9\}$. We use the released MagicBrush
epoch-52, SD3-UltraEdit, and InstructPix2Pix checkpoints; UltraEdit receives an all-white mask and an empty negative prompt, and InstructPix2Pix uses a DDIM
scheduler. Each table entry averages the five text-guidance settings equally.
GAN-edit uses the released regionwise GAN~\citep{ma2022regionwise} at
$256\times256$ with irregular masks covering $20$--$40\%$ of the image; its
output is bicubically restored to $512\times512$.

\begin{figure}[tb]
\centering
\includegraphics[width=\columnwidth]{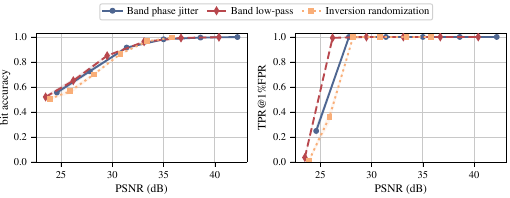}
\caption{Recovery under method-aware, key-agnostic attacks on SD~2.1.
Each marker shows a plotted operating point. PSNR is relative to the watermarked input.}
\label{fig:informed_attack}
\end{figure}

\paragraph{Method-aware, key-agnostic attacks.}
The attacker knows the embedding band and algorithm but not the secret key,
message, or verifier output. Band phase jitter adds
$\epsilon_\omega^{\mathrm{jit}}\sim
\operatorname{Unif}[-\gamma_{\mathrm{jit}},\gamma_{\mathrm{jit}}]$ to each RGB Fourier
phase at normalized radii $[3/16,9/16]$. Band low-pass applies the Butterworth
gain $[1+(\rho/\rho_c)^8]^{-1/2}$. Inversion randomization performs null-prompt
DDIM inversion, replaces the phases of a fraction $p_{\mathrm{rnd}}$ of
eligible latent coefficients by independent uniform phases, and regenerates
the image. Phase edits preserve magnitudes and Hermitian symmetry. We use
\[
\begin{aligned}
\gamma_{\mathrm{jit}}&\in\{\pi/32,\pi/16,\pi/8,\pi/4,\pi/2\},\\
\rho_c&\in\{9/16,1/2,7/16,3/8,5/16\},\\
p_{\mathrm{rnd}}&\in\{.05,.10,.20,.40,.80\}.
\end{aligned}
\]
All three attacks modify the full known band rather than the unknown keyed
sites. Each strength uses $500$ SD~2.1 images over five keys. Figure~\ref{fig:informed_attack} plots BA and TPR at $1\%$ FPR against PSNR relative to the watermarked inputs. At the plotted points between $32$ and $37$\,dB, BA is about $0.96$--$1.00$ and TPR is near one. At the lowest plotted PSNR for each attack (about $24$--$25$\,dB), BA is $0.50$--$0.56$ and TPR is about $0.01$--$0.25$.

Table~\ref{tab:informed_attack} gives the operating points in Figure~\ref{fig:informed_attack}.

\begin{table}[tb]
\centering
\footnotesize
\setlength{\tabcolsep}{2.5pt}
\renewcommand{\arraystretch}{1.03}
\begin{tabular*}{\columnwidth}{@{\extracolsep{\fill}}lccccc@{}}
\toprule
Attack & PSNR (dB) & BA & TPR & LPIPS & CLIP-I \\
\midrule
\multirow{6}{*}{Phase jitter} & 42.2 & 0.999 & 1.00 & 0.02 & 0.99 \\
 & 38.6 & 0.995 & 1.00 & 0.03 & 0.99 \\
 & 35.0 & 0.981 & 1.00 & 0.05 & 0.98 \\
 & 31.4 & 0.915 & 1.00 & 0.08 & 0.97 \\
 & 27.8 & 0.725 & 1.00 & 0.12 & 0.96 \\
 & 24.6 & 0.555 & 0.25 & 0.17 & 0.94 \\
\midrule
\multirow{6}{*}{Low-pass} & 40.4 & 0.998 & 1.00 & 0.02 & 0.99 \\
 & 36.7 & 0.992 & 1.00 & 0.03 & 0.99 \\
 & 33.1 & 0.962 & 1.00 & 0.05 & 0.99 \\
 & 29.5 & 0.850 & 1.00 & 0.07 & 0.98 \\
 & 26.2 & 0.650 & 0.99 & 0.11 & 0.97 \\
 & 23.5 & 0.520 & 0.04 & 0.15 & 0.96 \\
\midrule
\multirow{6}{*}{Inv.\ random.} & 35.8 & 0.995 & 1.00 & 0.04 & 0.98 \\
 & 33.4 & 0.965 & 1.00 & 0.05 & 0.97 \\
 & 30.8 & 0.865 & 1.00 & 0.06 & 0.96 \\
 & 28.2 & 0.700 & 1.00 & 0.09 & 0.94 \\
 & 25.9 & 0.565 & 0.36 & 0.11 & 0.93 \\
 & 23.9 & 0.505 & 0.01 & 0.14 & 0.91 \\
\bottomrule
\end{tabular*}
\normalsize
\caption{SD~2.1 recovery at the operating points in Figure~\ref{fig:informed_attack}. }
\label{tab:informed_attack}
\end{table}

\subsection{Aggregation and Reporting}
For strength sweeps, we average images and keys at each strength, then weight
strengths and attack rows equally. \emph{Post Avg.}, also written (Post.), is the unweighted mean
over the nine fixed post-processing attacks, excluding clean images and rotation;
\emph{Rot.} reports the $75^\circ$ rotation, and \emph{Overall Avg.} averages
all ten attacks.
\FloatBarrier

\section{Additional Experiments and Ablations}
\label{app:additional_experiments}

\subsection{Results on SDXL}
\label{sec:sdxl_results}

We apply the default configuration to SDXL's $4\times128\times128$ latent
without retuning; its $320$ selected pairs occupy $10\%$ of the eligible
candidates (Appendix~\ref{app:method_details}). Table~\ref{tab:sdxl} reports
the results, with baselines configured as in
Appendix~\ref{app:evaluation_protocol}.
\begin{table}[tb]
\centering
\setlength{\tabcolsep}{3.0pt}
\footnotesize
\begin{tabularx}{\columnwidth}{@{}>{\raggedright\arraybackslash}Xcccc@{}}
\toprule
Setting & TPR (Post.) $\uparrow$ & BA (Post.) & BA$_{\min}$ & FID $\downarrow$ \\
\midrule
\rowcolor{oursrow}
\textbf{Ours}
& \textbf{0.993} & \textbf{0.991}
& \textbf{0.982} & \textbf{25.29} \\
\midrule
\multicolumn{5}{c}{\textbf{Serialization order}}\\
\cmidrule(lr){1-5}
Z-order (Morton) & 0.971 & 0.973 & 0.933 & 25.31 \\
Row-major order & 0.909 & 0.894 & 0.851 & 25.34 \\
Random order & 0.893 & 0.877 & 0.826 & 25.32 \\
\midrule
\multicolumn{5}{c}{\textbf{Frequency pairing and support}}\\
\cmidrule(lr){1-5}
Random pairing & 0.886 & 0.862 & 0.608 & 25.40 \\
Radial support & 0.873 & 0.829 & 0.688 & 25.64 \\
\midrule
\multicolumn{5}{c}{\textbf{Stratified repetition}}\\
\cmidrule(lr){1-5}
Unstratified support & 0.914 & 0.951 & 0.724 & 25.32 \\
Fixed bit assignment & 0.932 & 0.879 & 0.761 & 25.30 \\
\midrule
\multicolumn{5}{c}{\textbf{Robust aggregation}}\\
\cmidrule(lr){1-5}
Mean aggregation & 0.928 & 0.938 & 0.752 & 25.29 \\
\bottomrule
\end{tabularx}
\normalsize
\caption{Component and serialization ablation on COCO with SD~2.1. BA (Post.) and TPR (Post.) average the nine fixed post-processing attacks, excluding clean images and rotation; TPR is measured at $1\%$ FPR. BA$_{\min}$ is the lowest per-bit accuracy over these conditions. FID follows the clean fidelity protocol.}
\label{tab:components}
\end{table}
\begin{table*}[tb]
\centering
\footnotesize
\setlength{\tabcolsep}{1pt}
\renewcommand{\arraystretch}{1.05}
\begin{tabular*}{\textwidth}{
@{\extracolsep{\fill}}
lcccccccccc>{\columncolor{oursrow}}c@{}}
\toprule
\multicolumn{1}{c}{\multirow{2}{*}{Attack}}
& \multicolumn{11}{c}{Methods} \\
\cmidrule(l){2-12}& DwtDct& DwtDctSvd& RivaGAN& Stable Sig.& Tree-Ring& RingID& Gaussian Shad.& PRC& Spherical& GaussMarker& Ours \\
\midrule
Clean& 0.815& 0.999& 0.990& 0.998& \textsc{N/A}& \textsc{N/A}& 0.999& 1.000& 1.000& 1.000& 1.000 \\
JPEG& 0.628& 0.621& 0.945& 0.812& \textsc{N/A}& \textsc{N/A}& 0.989& 0.982& 0.972& 0.993& 0.996 \\
Random crop& 0.523& 0.615& 0.855& 0.796& \textsc{N/A}& \textsc{N/A}& 0.976& 0.985& 0.908& 0.990& 0.992 \\
Random drop& 0.545& 0.993& 0.815& 0.712& \textsc{N/A}& \textsc{N/A}& 0.971& 0.990& 0.947& 0.971& 0.984 \\
Gaussian blur& 0.602& 0.718& 0.895& 0.675& \textsc{N/A}& \textsc{N/A}& 0.999& 0.997& 0.995& 0.998& 0.997 \\
Median filter& 0.574& 0.982& 0.830& 0.765& \textsc{N/A}& \textsc{N/A}& 0.999& 0.995& 0.994& 0.997& 0.995 \\
Gaussian noise& 0.535& 0.771& 0.875& 0.890& \textsc{N/A}& \textsc{N/A}& 0.947& 0.976& 0.835& 0.968& 0.988 \\
S\&P noise& 0.515& 0.435& 0.850& 0.825& \textsc{N/A}& \textsc{N/A}& 0.932& 0.969& 0.930& 0.994& 0.990 \\
Resize& 0.548& 0.528& 0.560& 0.560& \textsc{N/A}& \textsc{N/A}& 0.959& 0.983& 0.978& 0.959& 0.994 \\
Brightness& 0.788& 0.770& 0.820& 0.862& \textsc{N/A}& \textsc{N/A}& 0.998& 0.968& 0.980& 0.994& 0.993 \\
Rotation& 0.523& 0.923& 0.520& 0.872& \textsc{N/A}& \textsc{N/A}& 0.518& 0.504& 0.690& 0.990& 0.966 \\
\midrule
\textit{Overall Avg.}& 0.578& 0.736& 0.797& 0.777& \textsc{N/A}& \textsc{N/A}& 0.929& 0.935& 0.923& 0.985& 0.989 \\
\midrule
TPR (Clean)& 0.881& 1.000& 0.950& 1.000& 1.000& 1.000& 1.000& 1.000& 0.999& 1.000& 1.000 \\
TPR (Attacks)& 0.263& 0.608& 0.550& 0.565& 0.855& 0.929& 0.873& 0.881& 0.992& 0.992& 0.993 \\
FID $\downarrow$& 22.86& 22.40& 23.25& 23.36& 23.43& 23.42& 22.88& 22.78& 23.15& 23.09& 23.16 \\
CLIP cosine $\uparrow$& 0.3876& 0.3863& 0.3871& 0.3922& 0.3883& 0.3880& 0.3942& 0.3833& 0.3933& 0.3894& 0.3942 \\
\bottomrule
\end{tabular*}
\normalsize
\caption{SDXL results on COCO. \emph{Overall Avg.} averages the nine fixed
post-processing attacks and the $75^\circ$ rotation; clean images are reported
separately. TPR is measured at
$1\%$ FPR; Tree-Ring and RingID support detection only. Each method uses its
configured message length.}
\label{tab:sdxl}
\end{table*}

\paragraph{Repetition scaling.}
With $B=256$ and $C=4$, $M_{\mathrm{pair}}=64R$. The $64\times64$ grid permits $R\le12$, whereas the $128\times128$ grid permits $R\le50$. Table~\ref{tab:sdxl_repetition} shows that recovery improves while occupancy is moderate, then declines at $R=40$ and $50$ as the candidate pool is nearly exhausted.

\begin{table}[tb]
\centering
\footnotesize
\setlength{\tabcolsep}{3pt}
\begin{tabularx}{\columnwidth}{@{}*{6}{>{\centering\arraybackslash}X}@{}}
\toprule
$R$ & $M_{\mathrm{pair}}$ & Occ. & BA (Post.) & TPR (Post.) & FID $\downarrow$ \\
\midrule
$1$  & $64$   & $2.0\%$  & 0.850 & 0.864 & 23.17 \\
$3$  & $192$  & $5.9\%$  & 0.960 & 0.968 & 23.16 \\
\rowcolor{oursrow}
$\mathbf{5}$  & $\mathbf{320}$  & $\mathbf{9.9\%}$
& $\mathbf{0.992}$ & $\mathbf{0.995}$ & $\mathbf{23.16}$ \\
$9$  & $576$  & $17.8\%$ & 0.997 & 0.999 & 23.20 \\
$15$ & $960$  & $29.6\%$ & 0.998 & 0.999 & 23.28 \\
$25$ & $1600$ & $49.4\%$ & 0.996 & 0.998 & 23.43 \\
$40$ & $2560$ & $79.0\%$ & 0.979 & 0.992 & 23.78 \\
$50$ & $3200$ & $98.8\%$ & 0.955 & 0.981 & 24.12 \\
\bottomrule
\end{tabularx}
\normalsize
\caption{Repetition scaling on SDXL. $M_{\mathrm{pair}}=64R$ pairs are selected from $3240$ eligible candidates; Occ.\ is their fraction. BA (Post.) and TPR (Post.) average the nine fixed post-processing attacks, excluding rotation; FID uses clean images. $R=5$ is the default.}
\label{tab:sdxl_repetition}
\end{table}

\subsection{Regeneration and Editing Attacks}
\label{sec:regen_exp}

\paragraph{Regeneration.}
On COCO with SD~2.1, DwtDct, DwtDctSvd, and RivaGAN stay near chance ($0.48$--$0.56$) on all three attacks. Ours attains the highest BA under Regen-Diff ($0.997$) and Rinse-$2\times$Diff ($0.982$) and the highest average ($0.968$, Table~\ref{tab:regen}). Under Regen-VAE, Robust-Wide ($0.942$) and TrustMark ($0.937$) lead, and ours ($0.925$) is the highest among latent watermarks.

\paragraph{Editing.}
Ours attains the highest average BA ($0.955$) and the highest BA on MagicBrush ($0.964$) and UltraEdit ($0.902$, against $0.861$ for the best baseline). Robust-Wide leads on InstructPix2Pix ($0.964$ against $0.953$), and every latent watermark reaches at least $0.999$ on GAN-edit.

\begin{table*}[tb]
\centering
\small
\setlength{\tabcolsep}{2.5pt}
\renewcommand{\arraystretch}{1.08}
\begin{tabularx}{\textwidth}{@{}l c *{7}{>{\centering\arraybackslash}X}@{}}
\toprule
\multirow{2}{*}{Method} & \multirow{2}{*}{$B$}
& \multicolumn{3}{c}{Regeneration} & \multicolumn{4}{c}{Editing} \\
\cmidrule(lr){3-5}\cmidrule(l){6-9}
& & Regen-Diff & Rinse-$2\times$Diff & Regen-VAE
& MagicBrush & UltraEdit & InstructP2P. & GAN-edit \\
\midrule
DwtDct        & 32
& $0.489\pm0.007$
& $0.499\pm0.003$
& $0.502\pm0.007$
& $0.503\pm0.013$
& $0.489\pm0.021$
& $0.533\pm0.013$
& $0.499\pm0.022$ \\

DwtDctSvd     & 32
& $0.501\pm0.011$
& $0.482\pm0.005$
& $0.477\pm0.003$
& $0.492\pm0.018$
& $0.496\pm0.019$
& $0.485\pm0.011$
& $0.483\pm0.034$ \\

RivaGAN       & 32
& $0.559\pm0.006$
& $0.540\pm0.005$
& $0.512\pm0.003$
& $0.673\pm0.012$
& $0.521\pm0.023$
& $0.612\pm0.015$
& $0.991\pm0.003$ \\

TrustMark     & 100
& $0.709\pm0.005$
& $0.573\pm0.003$
& $0.937\pm0.003$
& $0.853\pm0.018$
& $0.673\pm0.012$
& $0.812\pm0.035$
& $0.954\pm0.013$ \\

Robust.       & 64
& $0.969\pm0.003$
& $0.932\pm0.002$
& $\bm{0.942\pm0.006}$
& $0.945\pm0.015$
& $0.803\pm0.007$
& $\bm{0.964\pm0.011}$
& $0.983\pm0.006$ \\

PRC           & 100
& $0.991\pm0.004$
& $0.937\pm0.008$
& $0.752\pm0.012$
& $0.931\pm0.023$
& $0.806\pm0.031$
& $0.836\pm0.072$
& $\bm{1.000\pm0.000}$ \\

Spherical     & 100
& $0.996\pm0.002$
& $0.977\pm0.004$
& $0.874\pm0.004$
& $0.939\pm0.029$
& $0.861\pm0.016$
& $0.925\pm0.024$
& $\bm{1.000\pm0.000}$ \\

GaussMarker & 100
& $0.980\pm0.002$
& $0.950\pm0.005$
& $0.923\pm0.007$
& $0.949\pm0.022$
& $0.861\pm0.018$
& $0.935\pm0.020$
& $0.999\pm0.001$ \\

\rowcolor{oursrow}
\textbf{Ours} & \textbf{100}
& $\bm{0.997\pm0.002}$
& $\bm{0.982\pm0.005}$
& $0.925\pm0.010$
& $\bm{0.964\pm0.014}$
& $\bm{0.902\pm0.019}$
& $0.953\pm0.015$
& $0.999\pm0.001$ \\
\bottomrule
\end{tabularx}
\normalsize
\caption{Bit accuracy under regeneration and editing attacks on SD~2.1. $B$ denotes the evaluated message length in bits. ``Robust.'' abbreviates Robust-Wide, and ``InstructP2P.'' abbreviates InstructPix2Pix. Entries give BA with the sample standard deviation over five keys. Bold marks the highest mean in each column.}
\label{tab:regen}
\end{table*}

\subsection{Component and Structure Ablations}
\label{sec:module_ablation}

Controlled ablations follow Appendix~\ref{app:evaluation_protocol} on matched SD~2.1 inputs. Each variant changes only the named component, keeping the relative-phase encoder and phase-site count fixed.

\paragraph{Component contributions.}
Table~\ref{tab:components} replaces one design choice at a time. The serialization rows reorder the same pool of $797$ adjacent frequency pairs by Morton rank, row-major rank, or one of five fixed random permutations before stratification. These rows keep $B=256$, $R=5$, $C=4$, $320$ selected pairs, and $1280$ phase sites, with the band, margin, and decoder fixed; reordering changes only the stratum membership and hence which pairs the key selects. Random pairing breaks grid adjacency, and radial support uses concentric rings. Unstratified sampling removes the strata while keeping $|\mathcal{J}_i|=R$; fixed assignment replaces the keyed per-stratum permutation with index order. The mean-aggregation variant decodes each bit by averaging its five site scores. BA$_{\min}$ exposes errors concentrated on particular bits. Among the serialization rows, Hilbert order attains the highest TPR, BA, and BA$_{\min}$. Z-order, which shares its recursive squares, follows at BA $0.973$ and BA$_{\min}$ $0.933$, whereas row-major and random order drop to BA $0.894$ and $0.877$.

\paragraph{Per-attack module breakdown.}
Table~\ref{tab:module_attack_breakdown} expands the five main-paper module combinations into the nine fixed post-processing attacks and rotation. Disabling Hilbert uses frequency pairs in row-major order; disabling robust recovery uses unstratified repetition with mean aggregation; disabling synchronization uses identity alignment.

\begin{table*}[tb]
\centering
\small
\setlength{\tabcolsep}{3pt}
\renewcommand{\arraystretch}{1.08}
\begin{tabularx}{\textwidth}{@{}>{\raggedright\arraybackslash}p{0.20\textwidth}*{6}{>{\centering\arraybackslash}X}@{}}
\toprule
\multicolumn{7}{l}{\textit{(a) Clean and fixed attacks}} \\
\midrule
Variant & Clean & JPEG & Crop & Drop & G. blur & Median \\
\midrule
Hilbert & 0.998/0.975 & 0.968/0.902 & 0.905/0.842 & 0.790/0.786 & 0.985/0.923 & 0.952/0.891 \\
Robust Rec. & 0.999/0.999 & 0.941/0.909 & 0.902/0.883 & 0.844/0.851 & 0.950/0.923 & 0.931/0.912 \\
Hilbert + Robust Rec. & 1.000/1.000 & 0.998/0.995 & 0.994/0.991 & 0.982/0.984 & 0.999/0.995 & 0.998/0.993 \\
Hilbert + Sync. & 0.998/0.975 & 0.968/0.902 & 0.905/0.842 & 0.790/0.786 & 0.985/0.923 & 0.952/0.891 \\
\rowcolor{oursrow}
\textbf{All modules}& \textbf{1.000/1.000}& \textbf{0.998/0.995}& \textbf{0.994/0.991}& \textbf{0.982/0.984}& \textbf{0.999/0.995}& \textbf{0.998/0.993}\\
\bottomrule
\end{tabularx}
\\
\begin{tabularx}{\textwidth}{@{}>{\raggedright\arraybackslash}p{0.20\textwidth}*{7}{>{\centering\arraybackslash}X}@{}}
\toprule
\multicolumn{8}{l}{\textit{(b) Remaining attacks and averages}} \\
\midrule
Variant & G. noise & S\&P & Resize & Bright. & Post Avg. & Rot. & Overall Avg. \\
\midrule
Hilbert& 0.880/0.837& 0.850/0.821& 0.920/0.858& 0.962/0.919& 0.912/0.864& 0.008/0.501& 0.822/0.828 \\
Robust Rec. & 0.889/0.883 & 0.881/0.871 & 0.908/0.893 & 0.931/0.924 & 0.909/0.894 & 0.008/0.501 & 0.819/0.855 \\
Hilbert + Robust Rec.& 0.990/0.988& 0.994/0.990& 0.996/0.992& 0.986/0.991& 0.993/0.991& 0.008/0.501& 0.895/0.942 \\

Hilbert + Sync.& 0.880/0.837& 0.850/0.821& 0.920/0.858& 0.962/0.919& 0.912/0.864& 0.955/0.961& 0.917/0.874 \\

\rowcolor{oursrow}
\textbf{All modules}& \textbf{0.990/0.988}& \textbf{0.994/0.990}& \textbf{0.996/0.992}& \textbf{0.986/0.991}& \textbf{0.993/0.991}& \textbf{0.993/0.989}& \textbf{0.993/0.991} \\

\bottomrule
\end{tabularx}
\normalsize
\caption{Per-attack module ablation on COCO with SD~2.1. Variant names indicate Hilbert-ordered support, robust recovery, and rotation synchronization. Entries report TPR@$1\%$FPR/BA. Post Avg. averages the nine fixed post-processing attacks; Overall Avg. additionally includes Rot. ($|\vartheta|=75^\circ$). Clean images are excluded from both averages. Every row uses the same $1{,}000$ images and five keys.}
\label{tab:module_attack_breakdown}
\end{table*}
\paragraph{Hyperparameter sensitivity.}
\label{sec:parameter_ablation}
Table~\ref{tab:hyper} gives the numerical grid underlying Figure~\ref{fig:ablation}(a), (b), and (d), varying one parameter at a time on the same SD~2.1 subset. The equal-width normalized bands are $\mathcal{B}_1=[1/32,13/32]$, $\mathcal{B}_2=[3/16,9/16]$, $\mathcal{B}_3=[1/8,1/2]$, and $\mathcal{B}_4=[5/16,11/16]$.

\begin{table}[tb]
\centering
\setlength{\tabcolsep}{2.2pt}
\footnotesize
\begin{tabular*}{\columnwidth}{@{\extracolsep{\fill}}ccccc@{}}
\toprule
Parameter & Value & BA (Post.) $\uparrow$ & TPR (Post.) $\uparrow$ & FID $\downarrow$ \\
\midrule

\multirow[c]{5}{*}{Repetitions $R$}
& $1$ & 0.845 & 0.858 & 25.20 \\
& $3$ & 0.954 & 0.961 & 25.23 \\
& $\mathbf{5}$ & \textbf{0.991} & \textbf{0.993} & \textbf{25.29} \\
& $7$ & 0.978 & 0.991 & 25.45 \\
& $9$ & 0.956 & 0.981 & 25.63 \\

\midrule
\multirow[c]{5}{*}{Margin $\mu$}
& $0.1$ & 0.958 & 0.972 & 25.27 \\
& $\mathbf{0.3}$ & \textbf{0.991} & \textbf{0.993} & \textbf{25.29} \\
& $0.5$ & 0.995 & 0.996 & 26.11 \\
& $0.7$ & 0.981 & 0.989 & 26.30 \\
& $0.9$ & 0.973 & 0.984 & 26.90 \\
\midrule
\multirow[c]{4}{*}{Band $\mathcal{B}$}
& $\mathcal{B}_1$ & 0.972 & 0.984 & 26.70 \\
& $\mathbf{\mathcal{B}_2}$ & \textbf{0.991} & \textbf{0.993} & \textbf{25.29} \\
& $\mathcal{B}_3$ & 0.982 & 0.990 & 25.59 \\
& $\mathcal{B}_4$ & 0.812 & 0.842 & 25.35 \\
\bottomrule
\end{tabular*}
\normalsize
\caption{Hyperparameter sensitivity on SD~2.1. BA (Post.) and TPR (Post.) average the nine fixed post-processing attacks, excluding clean images and rotation; FID is measured on clean images. Bold parameter values mark the defaults.}
\label{tab:hyper}
\end{table}

\paragraph{Empirical validation of the recovery model.}
\label{sec:recovery_model_exp}
The recovery analysis assumes that DDIM inversion preserves the relative phase of adjacent Fourier coefficients. We evaluate this assumption on $1{,}000$ clean watermarked images per backbone, balanced over five keys and generated with the default 50-step schedules. For each image and site $j$, define
\begin{equation}
\varepsilon_j^{\mathrm{inv}}=\left|\operatorname{wrap}\!\left(
\Delta_j(\widehat{\mathbf{Z}})-\Delta_j(\widetilde{\mathbf{Z}})\right)\right|.
\label{eq:relative_phase_error}
\end{equation}
This is exactly the drift difference of Theorem~\ref{thm:hilbert_neighbor_recovery}, so a site retains its embedded sign whenever $\varepsilon_j^{\mathrm{inv}}<\arcsin\mu$; the default $\mu=0.3$ gives $\arcsin\mu\approx0.305$\,rad. As a control, nonadjacent frequency pairs are drawn uniformly without replacement from the same valid frequency set, while the channel assignments, message, site budget, phase margin, and decoder remain fixed. Intermediate separations are probed on the same inverted latents: pairs with $\|\omega'-\omega\|_1=d$ for $d\in\{2,4,8,16,32\}$ are drawn from band coefficients unused by the embedding, measuring the drift difference at separation $d$ without re-embedding. Figure~\ref{fig:phase_recovery} plots the error distributions and their $95$th percentiles across separations. The CDF value at $\arcsin\mu$ gives the fraction of sites satisfying the sufficient recovery condition.

\subsection{Ablation on Diffusion Sampling Settings}
\label{app:sampling_settings}

\paragraph{Controlled timestep grid.}
We vary the DDIM generation and inversion timesteps over $\{10,20,30,40,50\}$ on COCO with SD~2.1, keeping all other settings at their defaults and reusing the same $1{,}000$ prompt--latent--message tuples. Table~\ref{tab:sampling_steps} shows that clean BA remains between $0.9987$ and $0.9999$ across all settings.

\begin{table}[tb]
\centering
\footnotesize
\setlength{\tabcolsep}{3.2pt}
\renewcommand{\arraystretch}{1.08}
\begin{tabular*}{\columnwidth}{@{\extracolsep{\fill}}cccccc@{}}
\toprule
\multirow{2}{*}{\shortstack{Generation\\timesteps}}
& \multicolumn{5}{c}{Inversion timesteps} \\
\cmidrule(l){2-6}
& $10$ & $20$ & $30$ & $40$ & $50$ \\
\midrule
$10$ & $0.9987$ & $0.9989$ & $0.9996$ & $0.9995$ & $0.9995$ \\
$20$ & $0.9996$ & $0.9997$ & $0.9998$ & $0.9998$ & $0.9998$ \\
$30$ & $0.9997$ & $0.9999$ & $0.9999$ & $0.9999$ & $0.9999$ \\
$40$ & $0.9997$ & $0.9998$ & $0.9998$ & $0.9998$ & $0.9998$ \\
$50$ & $0.9997$ & $0.9998$ & $0.9998$ & $0.9999$ & $0.9999$ \\
\bottomrule
\end{tabular*}
\normalsize
\caption{Clean bit accuracy under different DDIM generation and inversion
timesteps.}
\label{tab:sampling_steps}
\end{table}

\paragraph{Generation solver.}
We next replace the generation solver with DPM-Solver++ or UniPC at $50$ steps, keeping the default 50-step DDIM inversion for verification. Table~\ref{tab:solver_detail} reports the per-attack results on the same $1{,}000$ images.

\begin{table}[tb]
\centering
\footnotesize
\setlength{\tabcolsep}{3pt}
\begin{tabular*}{\columnwidth}{@{\extracolsep{\fill}}lccc@{}}
\toprule
Condition & DDIM & DPM-Solver++ & UniPC \\
\midrule
Clean       & 1.0000 & 0.9999 & 0.9998 \\
Brightness  & 0.9910 & 0.9908 & 0.9906 \\
G. blur     & 0.9950 & 0.9951 & 0.9948 \\
Median      & 0.9930 & 0.9931 & 0.9929 \\
JPEG        & 0.9950 & 0.9951 & 0.9948 \\
Resize      & 0.9920 & 0.9921 & 0.9919 \\
Post Avg.   & 0.9932 & 0.9932 & 0.9930 \\
FID $\downarrow$
            & $25.29$
            & $25.24$
            & $25.26$ \\
\bottomrule
\end{tabular*}
\normalsize
\caption{Ablation of the generation solver on COCO with SD~2.1. Entries report BA under the listed attacks; all methods are verified with 50-step DDIM inversion. \emph{Post Avg.} averages the five listed attacks and excludes clean images. FID is evaluated separately for each solver.}
\label{tab:solver_detail}
\end{table}

\paragraph{Backbone, inversion budget, and guidance.}
Table~\ref{tab:generalization} evaluates different diffusion backbones, DDIM inversion steps, and generation guidance. Backbone rows use 50-step DDIM generation and inversion with generation guidance $7.5$. The remaining rows use SD~2.1 and vary one setting while keeping the generation solver and watermark parameters fixed.

\begin{table}[tb]
\centering
\footnotesize
\setlength{\tabcolsep}{3pt}
\begin{tabular*}{\columnwidth}{@{\extracolsep{\fill}}llcc@{}}
\toprule
Factor & Setting & BA (Post.) & FID $\downarrow$ \\
\midrule
\multirow[c]{3}{*}{Backbone}
         & SD~1.5 & 0.990 & 25.48 \\
         & \textbf{SD~2.1} & \textbf{0.991} & \textbf{25.29} \\
         & SDXL & 0.992 & 23.16 \\
\midrule
\multirow[c]{3}{*}{DDIM inv. steps}
         & $10$ & 0.978 & \textsc{N/A} \\
         & $25$ & 0.988 & \textsc{N/A} \\
         & $\mathbf{50}$ & \textbf{0.991} & \textsc{N/A} \\
\midrule
\multirow[c]{3}{*}{Gen. guidance}
         & $3$ & 0.994 & 24.84 \\
         & $\mathbf{7.5}$ & \textbf{0.991} & \textbf{25.29} \\
         & $12$ & 0.979 & 26.18 \\
\bottomrule
\end{tabular*}
\normalsize
\caption{Sensitivity to the diffusion backbone, DDIM inversion steps, and generation guidance. Dashes denote metrics that do not apply.}
\label{tab:generalization}
\end{table}

\subsection{Effect of Message Length}
\label{sec:message_length}

We vary $B$ under the default phase site cap $M_{\max}=1280$, setting $R=\lfloor M_{\max}/B\rfloor$ and $M=RB$. Thresholds follow the binomial null of Proposition~\ref{prop:validity}, with FPR at most $1\%$. As shown in Table~\ref{tab:message_length} and Figure~\ref{fig:ablation}(c), recovery is stable through $B=256$ and declines as the cap reduces $R$ at larger message lengths.

\begin{table}[tb]
\centering
\footnotesize
\setlength{\tabcolsep}{2.5pt}
\renewcommand{\arraystretch}{1.05}
\begin{tabular*}{\columnwidth}{@{\extracolsep{\fill}}cccccc@{}}
\toprule
$B$ & Threshold & $R$ & $M$ & BA $\uparrow$ & TPR $\uparrow$ \\
\midrule
$64$   & $42/64$    & $20$ & $1280$ & 0.997 & 0.999 \\
$128$  & $78/128$   & $10$ & $1280$ & 0.995 & 0.998 \\
$256$  & $148/256$  & $5$  & $1280$ & 0.991 & 0.993 \\
$512$  & $283/512$  & $2$  & $1024$ & 0.981 & 0.988 \\
$1024$ & $550/1024$ & $1$  & $1024$ & 0.965 & 0.971 \\
\bottomrule
\end{tabular*}
\normalsize
\caption{Effect of message length on SD~2.1 with $M_{\max}=1280$. Thresholds follow the binomial null at FPR $\le1\%$; BA and TPR average the nine fixed post-processing attacks, excluding clean images and rotation.}
\label{tab:message_length}
\end{table}

\paragraph{Comparison at matched lengths.}
Table~\ref{tab:payload} compares recovery on SD~2.1 for $100$-bit messages. Gaussian Shading uses $128$ native slots ($f_c=2$, $f_{hw}=8$) with $28$ random padding bits. Hilbert uses $R=12$ and $1{,}200$ phase sites. BA counts the $100$ information bits. For PRC under rotation, an empty decode is scored as a BA of $0.5$.

\begin{table}[tb]
\centering
\footnotesize
\setlength{\tabcolsep}{1.0pt}
\renewcommand{\arraystretch}{1.03}
\begin{tabular*}{\columnwidth}{@{\extracolsep{\fill}}lcccc>{\columncolor{oursrow}}c@{}}
\toprule
Attack & Gauss.\ Shad. & PRC & Spherical & GaussMarker & \textbf{Ours} \\
\midrule
JPEG & 0.992 & 0.988 & 0.975 & 0.990 & 0.997 \\
Random crop & 0.984 & 0.989 & 0.931 & 0.992 & 0.996 \\
Random drop & 0.981 & 0.992 & 0.960 & 0.980 & 0.993 \\
Gaussian blur & 0.999 & 0.997 & 0.996 & 0.999 & 0.997 \\
Median filter & 0.999 & 0.996 & 0.995 & 0.996 & 0.996 \\
Gaussian noise & 0.966 & 0.984 & 0.880 & 0.981 & 0.994 \\
S\&P noise & 0.956 & 0.979 & 0.947 & 0.997 & 0.995 \\
Resize & 0.973 & 0.987 & 0.982 & 0.950 & 0.996 \\
Brightness & 0.999 & 0.976 & 0.982 & 0.993 & 0.997 \\
Rotation & 0.515 & 0.500 & 0.687 & 0.986 & 0.992 \\
\midrule
\emph{Overall} BA & 0.937 & 0.939 & 0.934 & 0.987 & 0.995 \\
\emph{Overall} TPR & 0.867 & 0.873 & 0.990 & 0.989 & 0.998 \\
\bottomrule
\end{tabular*}
\normalsize
\caption{Watermark recovery with $100$-bit messages on SD~2.1. Attack rows report BA, and \emph{Overall} averages the ten attacks. TPR is measured at $1\%$ FPR. }
\label{tab:payload}
\end{table}

\subsection{Practical Verification}
\label{app:practical_verification}

\paragraph{Verification latency.}
On SD~2.1 with $256$-bit messages and a batch size of one, Hilbert Watermarking takes $1.93$\,s per image on average on an NVIDIA A100 (80\,GB), including one DDIM inversion. The $181$-angle rotation search ($-90^\circ$ to $90^\circ$ in $1^\circ$ steps) and latent-space decoding together take about $0.06$\,s per image.

\paragraph{Exact-message recovery.}
Let EMR be the fraction of images whose $B$-bit message is decoded without error. An image has $B(1-\mathrm{BA})$ bit errors on average, so Markov's inequality gives
\begin{equation}
\mathrm{EMR}\ge\max\{0,\,1-B(1-\mathrm{BA})\}.
\label{eq:emr_bound}
\end{equation}
Allowing for rounding, clean SD~2.1 images have $\mathrm{BA}\ge0.99995$ at $B=256$ (Table~\ref{tab:main}) and GAN-edit has $\mathrm{BA}\ge0.9985$ at $B=100$ (Table~\ref{tab:regen}), which give EMR of at least $98.7\%$ and $85\%$.

\subsection{Fixed-Key Distinguishability}
\label{app:fixed_key}

Proposition~\ref{prop:invariance} averages over keys, whereas a deployment uses one key. We fix one key and one $256$-bit message for Hilbert Watermarking and one ring pattern for Tree-Ring, and train binary classifiers to separate watermarked from unwatermarked samples.

We take one caption from each of $1{,}500$ COCO~2017 images, each with its own seed. Each caption and initial noise sample yields three SD~2.1 images under the default sampling settings (unwatermarked, Hilbert and Tree-Ring). The captions are split into $800$ training, $200$ validation, and $500$ test groups, so each method is tested on $500$ watermarked and $500$ unwatermarked samples. For each method, a ResNet-18 classifies the generated images and a two-layer MLP classifies the flattened initial noise, $\widetilde{\mathbf{z}}_T$ against $\mathbf{z}_T$. Each classifier is trained with three seeds and selected on the validation set, and we report the mean test ROC-AUC.

The image and latent AUCs are $0.51$ and $0.53$ for Hilbert Watermarking and $0.78$ and $0.99$ for Tree-Ring.

\subsection{Comparison with Latent Angular Watermarking}
\label{app:law}

The concurrent Latent Angular Watermarking (LAW) \citep{zheng2026law} partitions the latent entries into disjoint pairs and encodes each bit by rotating an encoding pair relative to a reference pair. Hilbert Watermarking instead rotates the relative phase of adjacent Fourier coefficients, with three consequences. First, a gain whose phase varies slowly across the spectrum, as under blurring or JPEG compression, cancels in the phase difference of adjacent frequencies (Proposition~\ref{prop:cancel}), whereas such filtering mixes neighboring latent entries. Second, each Fourier coefficient depends on the whole latent, so removing a region attenuates all sites instead of erasing the pairs inside it; BA under random drop is $0.982/0.984$ on SD~1.5/2.1 (Table~\ref{tab:robust_main}). Third, the embedding leaves every Fourier magnitude unchanged, so the power spectrum of the initial noise is preserved in every realization.

\section{Generalization Beyond DDIM}
\label{app:generalizability}

Hilbert Watermarking can be instantiated on any text-to-image generator that starts from a real-valued Gaussian spatial latent and provides deterministic inversion. We deploy it on Stable Diffusion~3 (SD3) \citep{esser2024scaling} and FLUX.1-DEV \citep{blackforestlabs2024flux}, embedding in the native spatial latent before sampling and, for FLUX.1-DEV, before the $2\times2$ latent patches are packed into transformer tokens.

\paragraph{Models and settings.}
SD3 uses a first-order Euler solver with $50$ generation and $20$ inversion steps at $1024\times1024$ on DrawBench prompts; FLUX.1-DEV uses RF-Solver \citep{wang2025taming} with $30$ steps each at $512\times512$ on COCO prompts. Inversion is null-text in both cases. Both embed the default $B=256$, $R=5$, $\mu=0.3$ configuration, with the same normalized band $\mathcal{B}_{H,W}$ and the same $M=RB=1280$ phase sites on each native latent grid.

\paragraph{Results.}
We evaluate $1{,}000$ images per model, balanced over five keys, and report the mean over keys in Table~\ref{tab:flow_generalization}.

\begin{table}[tb]
\centering
\footnotesize
\setlength{\tabcolsep}{3pt}
\begin{tabular*}{\columnwidth}{@{\extracolsep{\fill}}lcccc@{}}
\toprule
\multirow{2}{*}[-2.4pt]{Condition} & \multicolumn{2}{c}{SD3} & \multicolumn{2}{c}{FLUX.1-DEV} \\
\cmidrule(lr){2-3}\cmidrule(l){4-5}
& BA & TPR & BA & TPR \\
\midrule
Clean           & 0.998 & 0.999 & 0.999 & 1.000 \\
Brightness      & 0.981 & 0.967 & 0.974 & 0.952 \\
Gaussian blur   & 0.993 & 0.997 & 0.989 & 0.993 \\
Median filter   & 0.990 & 0.994 & 0.986 & 0.989 \\
JPEG            & 0.992 & 0.996 & 0.988 & 0.992 \\
Resize          & 0.988 & 0.990 & 0.983 & 0.983 \\
\bottomrule
\end{tabular*}
\normalsize
\caption{Watermark recovery on SD3 and FLUX.1-DEV. TPR is measured at $1\%$ FPR; parameters follow Appendix~\ref{app:evaluation_protocol}.}
\label{tab:flow_generalization}
\end{table}

\end{document}